\documentclass[twocolumn,aps,superscriptaddress,nofootinbib,floatfix,linenumbers]{revtex4}
\usepackage{amsfonts}
\usepackage{float}
\usepackage{placeins}
\usepackage{graphicx}
\usepackage{color,amsmath,amssymb,bm}
\usepackage{tensor}
\usepackage[dvipsnames]{xcolor}
\usepackage{booktabs}
\usepackage{hyperref}

\def\blfootnote{\xdef\@thefnmark{}\@footnotetext}

\newcommand{\beq}{\begin{equation}}
\newcommand{\eeq}{\end{equation}}
\newcommand{\bea}{\begin{eqnarray}}
\newcommand{\eea}{\end{eqnarray}}

\begin{document}

\title{Quarkonium production in pp collisions at top LHC energies within a Coalescence plus Fragmentation approach}

\author{Gloria Calà}
\thanks{\texttt{\href{mailto:gloria.cala@phd.unict.it}{gloria.cala@phd.unict.it}}}
\affiliation{Department of Physics and Astronomy, University of Catania, Via S. Sofia 64, I-95125 Catania}
\affiliation{INFN-Laboratori Nazionali del Sud, Via S. Sofia 62, I-95123 Catania, Italy}
\author{Vincenzo Minissale}
\thanks{\texttt{\href{mailto:vincenzo.minissale@dfa.unict.it}{vincenzo.minissale@dfa.unict.it}}}
\affiliation{Department of Physics and Astronomy, University of Catania, Via S. Sofia 64, I-95125 Catania}
\affiliation{INFN Sezione di Catania, Via S. Sofia 64, I-95123 Catania, Italy}
\author{Maria Lucia Sambataro}
\affiliation{Department of Physics and Astronomy, University of Catania, Via S. Sofia 64, I-95125 Catania}
\affiliation{INFN-Laboratori Nazionali del Sud, Via S. Sofia 62, I-95123 Catania, Italy}
\author{Vincenzo Greco}
\affiliation{Department of Physics and Astronomy, University of Catania, Via S. Sofia 64, I-95125 Catania}
\affiliation{INFN-Laboratori Nazionali del Sud, Via S. Sofia 62, I-95123 Catania, Italy}
\author{Salvatore Plumari}
\thanks{\texttt{\href{mailto:salvatore.plumari@dfa.unict.it}{salvatore.plumari@dfa.unict.it}}}
\affiliation{Department of Physics and Astronomy, University of Catania, Via S. Sofia 64, I-95125 Catania}
\affiliation{INFN-Laboratori Nazionali del Sud, Via S. Sofia 62, I-95123 Catania, Italy}

\date{\today}

\begin{abstract}
We investigate charmonium and bottomonium production in proton-proton collisions at top LHC energies with a hybrid coalescence-plus-fragmentation approach. The approach discussed in this work is the one that has shown success in describing the open heavy-flavor hadrochemistry in nucleus-nucleus and proton-proton collisions. Quarkonium formation at low and intermediate transverse momentum is computed via coalescence with the Wigner formalism, where the Wigner distributions are constructed from bound-state wave functions obtained by solving the Schr\"odinger equation with a Cornell potential. To isolate the role of medium effects in small systems and spatial and momentum correlations between heavy quarks and antiquarks, we compare three limiting scenarios for the heavy-quark phase-space distribution prior to hadronization: (i) direct hadronization from vacuum-like initial spectra without angular correlations for the momenta, and (ii) propagation of both charm and bottom quarks in a short-lived, high-multiplicity pp fireball followed by hadronization, where heavy quarks evolve according to a relativistic Boltzmann transport equation including elastic interactions (iii) adding also the spatial and momentum correlation for heavy quark and heavy antiquark pairs. We show that, if a deconfined QGP-like medium is assumed to form in $pp$ at LHC energies and a subsequent in-medium evolution is implemented, then the resulting coalescence component is enhanced at low $p_T$. While the inclusion of both medium evolution and pair correlations improves the description of the measured $J/\psi$, $\psi(2S)$, $\Upsilon(1S)$, $\Upsilon(2S)$ and $\Upsilon(3S)$ spectra within a common framework, with similar qualitative trends at both collision energies. 

\end{abstract}

\maketitle

\section{Introduction}
Heavy-flavor production in high-energy collisions provides a powerful tool to probe the Quark-Gluon Plasma (QGP). In particular, the production of quarkonium states ($Q\bar{Q}$ pairs), such as charmonium ($Q\!=\!c$) or bottomonium ($Q\!=\!b$), plays a central role in probing both perturbative and non-perturbative aspects of QCD. Due to their large masses, the initial production of $c\bar{c}$ or $b\bar{b}$ pairs occurs predominantly through hard partonic scatterings and can be calculated with perturbative QCD at next-to-leading order (NLO) \cite{Cacciari:2012ny,Cacciari:1998it,Cacciari:2005rk,Xu:2017hgt,Kniehl:2012ti}. However, the subsequent evolution and hadronization of these heavy quarks into bound states remain an open theoretical challenge.
Recent measurements by the ALICE Collaboration \cite{ALICE:2021dtt,ALICE:2021qlw,ALICE:2026htw} of inclusive quarkonium production in proton-proton ($pp$) collisions at LHC energies have provided high-precision data on transverse momentum and rapidity distributions. These results establish an essential baseline for understanding quarkonium production mechanisms and can play a crucial role in studies of larger collision systems like proton-nucleus ($pA$) and nucleus-nucleus ($AA$) collisions. 
Quarkonium production in elementary collisions has been investigated within several theoretical frameworks: the Color Evaporation Model (CEM) \cite{Fritzsch:1977ay,Chernyshev:2022gek}, the Non-Relativistic QCD (NRQCD) factorization approach \cite{Bodwin:1994jh, Ma:2014mri,Brambilla:2022ayc}, the Color Singlet Model \cite{Baier:1981uk,Lansberg:2011hi}. However, these models have achieved considerable success in describing high-$p_T$ quarkonium production, yet persistent tensions remain in the low and intermediate $p_T$ regime, as well as in the simultaneous description of yields and polarization observables. In addition, recent developments based on the EPOS4 framework have explored quarkonium production in $pp$ collisions using a Wigner-density projection formalism \cite{Song:2017phm,Song:2023zma}. 
Recently, quantum decoherence of quarkonium bound
states has been investigated within an open quantum
systems framework \cite{Rothkopf:2019ipj,Dong:2019unq,Akamatsu:2011se,Brambilla:2016wgg,Katz:2015qja,Delorme:2024rdo,Brambilla:2022ynh,Coci:2026puh}. For a comprehensive review of quarkonium production mechanisms and their phenomenological applications see Ref.s~\cite{Lansberg:2019adr,Rothkopf:2019ipj,Dong:2019unq}.

In recent years, significant progress has been made in understanding the hadronization of open heavy flavor through models that go beyond pure fragmentation. Some of them use the coalescence (or recombination) mechanism which has been widely used and has demonstrated significant success as a hadronization process in ultra-relativistic heavy-ion collisions at RHIC energies to explain key features of soft hadron production, such as transverse-momentum spectra, baryon-to-meson ratios, and the splitting of elliptic flow between mesons and baryons \cite{Greco:2003xt,Fries:2003vb,Greco:2003mm,Fries:2003kq,Molnar:2003ff}. Subsequent developments extended the model to include finite-width effects and off-shell dynamics \cite{Ravagli:2007xx,Ravagli:2008rt,Cassing:2009vt}.
More importantly for the present work, the model has been extensively employed to study heavy-flavour hadron chemistry in $AA$ collisions, providing a consistent description of charmed hadrons and their collective behavior \cite{Oh:2009zj,Plumari:2017ntm,Cho:2019lxb,He:2019vgs}.
The hybrid coalescence-plus-fragmentation approach has been shown to provide a unified and quantitative description of charmed hadron production in high energy collisions, from nucleus-nucleus ($AA$) collisions \cite{Plumari:2017ntm,Minissale:2023dct,Zhao:2023nrz} to proton-proton ($pp$) \cite{Minissale:2020bif,Minissale:2024gxx} at top LHC energies. Assuming that a short-lived and strongly interacting medium can be formed also in small systems such as $pp$ collisions, the coalescence-plus-fragmentation model has been shown to successfully reproduce the enhanced $\Lambda_c^+/D^0$ yield ratio measured by the ALICE 
Collaboration, which significantly exceeds the estimation coming from vacuum fragmentation alone.
Recent extensions have further demonstrated the predictive power of the coalescence framework for multi-heavy systems, including doubly and triply charmed baryons such as $\Xi_{cc}$ and $\Omega_{ccc}$ \cite{Minissale:2023dct}. In particular, the same framework was also able to account for the recently observed increase of the $\Xi_c/D^0$ ratio in $pp$ collisions at LHC energies. More recently, it has been extended to bottomed hadrons in $pp$ collisions,  showing a good agreement with the experimental data for $B$ mesons at high momentum, moreover it predicts an enhancement of $\Lambda_b$ baryons relative to $B^0$ mesons with a value for the baryon over meson ratio that approaches the unity in the very low momentum region  \cite{Minissale:2024gxx}. 

The unified hadronization framework provides a consistent description of both charm and bottom hadrons, although the evidence for recombination effects is more compelling in the charm sector. Overall, these findings suggest that mechanisms beyond independent fragmentation may influence heavy-flavor hadronization in $pp$ collisions at LHC energies.

Motivated by these recent studies, it is natural to explore whether a coalescence-plus-fragmentation approach can also be able to describe the quarkonium production in $pp$ collisions. In this picture, charm or bottom quarks produced in the initial hard scattering may recombine into charmonium or bottomonium states if they are sufficiently close in phase space, while the remaining quarks undergo the fragmentation process. 
The model incorporates a Wigner-function-based coalescence formalism to describe the recombination of heavy quark-antiquark pairs. 
This study seeks to provide a more unified description of heavy-flavor hadronization in $pp$ collisions, highlighting the role of coalescence as a common mechanism by assuming the presence of a medium in $pp$ collisions and underlying the production of both open heavy-flavor hadrons and quarkonia.

\section{QUARKONIUM WIGNER FUNCTION}\label{Sect1}
\subsection{Quark-antiquark potential}
Due to their large masses compared to the non-perturbative QCD scale $\Lambda_{\mathrm{QCD}}$, heavy quarks in bound states exhibit non-relativistic dynamics, and non-relativistic potential models provide an effective framework to both describe the interaction between heavy quarks and antiquarks, and extract key information on quarkonium properties.
%
At short distances, the strong interaction is perturbative and dominated by single $t$-channel gluon exchange, resulting in a Coulomb-like potential proportional to the strong coupling constant $\alpha_s$. 
At large distances, non-perturbative effects give rise to confinement, which can be effectively modeled by a linear potential term, in agreement with lattice QCD results. 
To interpolate between these two regimes, we adopt the Cornell potential \cite{Ortega:2018oae,Mateu:2018zym}, which has proven successful in describing charmonium and bottomonium spectroscopy across different collision systems. 
Therefore, in the non-relativistic limit, many of the features of the inter-quark interaction can be effectively described by 
\begin{equation}\label{VCornell}
    V_{Q\bar{Q}}^{Corn}(r)=-C_F\frac{\alpha_s^{Corn}}{r}+\sigma_{QCD} r\,,
\end{equation}
where $r$ is the relative distance between the quark and the antiquark, $C_F = (N_c^2-1)/(2N_c)=4/3$ is the color factor, $\alpha_s^{\mathrm{Corn}}$ is an effective coupling constant, and $\sigma_{\mathrm{QCD}}$ denotes the string tension. The parameters of the potential are fixed phenomenologically at zero temperature by reproducing the experimental quarkonium spectroscopy, and their values are reported in Table \ref{tab:TABLE I}.
%

\begin{table}[!h]
    \centering
    \begin{tabular}{|c|c|c|}
    \hline
         $Q\bar{Q}$ system & $\alpha_s^{Corn}$ & $\sigma_{QCD}\,[GeV^2]$ \\
    \hline
         $c\bar{c}$& $0.491\pm0.080$ & $0.164\pm0.011$ \\
         $b\bar{b}$ & $0.356\pm0.015$ & $0.207\pm0.011$ \\
    \hline
    \end{tabular}
    \caption{Parameters of the Cornell potential for Charmonium and Bottomonium systems taken from Ref. \cite{Mateu:2018zym}, with their respective uncertainties.}
    \label{tab:TABLE I}
\end{table}

\subsection{Time-independent Schr\"odinger equation}
We then explore $Q\bar{Q}$ system properties by numerically solving the Schr\"odinger equation for two-body systems (Charmonium and Bottomonium) and modeling the inter-quark interaction via the Cornell potential. 
For a two-particle interacting system (a quark and an antiquark in the case of mesons), the time-independent Schr\"odinger equation for the relative motion reduces to that of a single particle with mass $m$ equal to the reduced mass $\mu=m_1m_2/(m_1+m_2)$ of the two-body system, moving in the potential $V(r)$. 
When the potential depends only on the absolute value of the position vector $r\equiv |\mathbf{r}_1-\mathbf{r}_2|$, i.e. when it is a central potential such as the Cornell one, it is possible to solve the time-independent Schr\"odinger equation
\begin{equation}
    H\psi=\biggl[-\frac{\hbar^2}{2\mu}\nabla^2+V_{Q\bar{Q}}^{Corn}(r)\biggr]\psi(\textbf{r})=E_{nl}\psi(\textbf{r})\,,
\end{equation}
by separating the variables into radial and angular as follows $\psi(\textbf{r})\rightarrow\psi_{nlm}(r,\theta,\phi)=R_{nl}(r)Y_{lm}(\theta,\phi)$,
where $E_{nl}$ is the relative energy, and the $Y_{lm}(\theta,\phi)$'s are the spherical harmonics \cite{Ahmadov:2021lpl}. 

By introducing the reduced wave function $\chi_{nl}(r)=r\,R_{nl}(r)$, the radial part takes the form
\begin{equation}
    \frac{d^2\chi_{nl}}{dr^2}+\biggl\{\frac{2\mu}{\hbar^2}\biggl[E_{nl}-V_{Q\bar{Q}}^{Corn}(r)\biggr]-\frac{l(l+1)}{r^2}\biggr\}\chi_{nl}(r)=0\,,
\end{equation}
which is formally a one-dimensional Schr\"odinger equation, with an effective potential
\begin{equation}
    V_l^{eff}(r)=V_{Q\bar{Q}}^{Corn}(r)+\frac{l(l+1)\hbar^2}{2\mu r^2}\,,
\end{equation}
in which the second term represents the centrifugal force. 

From the resolution of the Schr\"odinger equation, 
we can determine the radial wave functions $R_{nl}(r)$ and energy eigenvalues $E_{nl}$ for the mesons of our interest. These eigenvalues represent the binding energy of the two-particle system, from which the mass of the hadron bound states with $Q=c,b$ can be obtained as
\begin{equation}\label{M_{th}}
    M_{th}=2m_{Q,\bar{Q}}+E_{nl}\,.
    \end{equation}
For the heavy-quark masses, we use the values $m_c=1.5\,\mbox{GeV}$ and $m_b=4.8\,\mbox{GeV}$.

The root-mean-square radii $r_{rms}=\sqrt{\langle r^2\rangle}$ have been numerically evaluated via
\begin{equation}
    \langle r^2\rangle=\int dr\,r^2 |r^2R_{nl}(r)|^2\,,
\end{equation}
with the results reported in Table \ref{tab:TABLE II}. 
The determination of the eigenfunctions allows us to construct the hadronic Wigner functions, which can be used to study the transverse momentum spectra of quarkonia. Furthermore, in Table \ref{tab:TABLE I} we have compared the theoretical predicted masses and the root-mean-square radii evaluated with the Cornell potential with those obtained with a Harmonic potential $V^{Harm.}(r)=r^2/(2 \mu \sigma_r^4)$. The parameters $\sigma_r$ are chosen to match the root-mean-square radius $\langle r^2\rangle$ of the quarkonium wave functions as follows: $\langle r^2\rangle=3\sigma^2/2$ for $1S$, $\langle r^2\rangle=5\sigma^2/2$ for $1P$, $\langle r^2\rangle=7\sigma^2/2$ for $2S$, $\langle r^2\rangle=9\sigma^2/2$ for $2P$ and $\langle r^2\rangle=11\sigma^2/2$ for $3S$ states \cite{Zhao:2023dvk}.

\setlength{\tabcolsep}{1.5pt} \renewcommand{\arraystretch}{0.95} 
\begin{table}[!h] \centering 
\begin{tabular}{lcccccc} \toprule Particle & $M_{\mathrm{exp}}$ & $M_{\mathrm{th}}^{Corn.}$ & $\langle r^2\rangle^{Corn.}$ & $M_{\mathrm{th}}^{\mathrm{Harm.}}$ & $\langle r^2\rangle^{\mathrm{Harm.}}$ & $\sigma_r^{\mathrm{Harm.}}$ \\ \midrule \hline $J/\psi$ & 3.097 & 3.035 & 0.173 & 3.498 & 0.182 & 0.348 \\ $\chi_c(1P)$ & 3.525 & 3.484 & 0.450 & 3.575 & 0.454 & 0.426 \\ $\psi(2S)$ & 3.686 & 3.653 & 0.727 & 3.761 & 0.715 & 0.452 \\ \hline \midrule $\Upsilon(1S)$ & 9.460 & 9.410 & 0.047 & 10.351 & 0.042 & 0.167 \\ $\chi_b(1P)$ & 9.899 & 9.890 & 0.154 & 10.140 & 0.153 & 0.247 \\ $\Upsilon(2S)$ & 10.023 & 10.002 & 0.240 & 10.318 & 0.237 & 0.260 \\ $\Upsilon(3S)$ & 10.355 & 10.371 & 0.509 & 10.426 & 0.518 & 0.307 \\ \bottomrule \end{tabular} 
\caption{Experimental masses [GeV] \cite{ParticleDataGroup:2024cfk}, Cornell-potential predictions, mean-square radii [$fm^2$], and comparison with the 3D isotropic harmonic-potential results for selected charmonium and bottomonium states, including the corresponding widths [fm]. The comparison for the $\chi_{cJ}$ and $\chi_{bJ}$ states is performed using the degeneracy-weighted average mass of the $1P$ multiplet, defined as
$\langle M_{\chi_Q}\rangle=(1M_{\chi_{Q0}}+3M_{\chi_{Q1}}+5M_{\chi_{Q2}})/9$, with $Q=c,b$. Here, $(2J+1)=1,3,5$ is the magnetic degeneracy of each state with total angular momentum $J=0,1,2$ respectively, and the denominator $9=\sum_{J=0}^{2}(2J+1)$ is the total degeneracy of the $1P$ multiplet.} \label{tab:TABLE II} \end{table}

\subsection{Wigner distribution function}
The definition of the meson Wigner distribution function of  two particles can be written as:
\begin{equation}\label{Phi_M^W con variabile s}
    W(\textbf{r},\textbf{q})=\frac{1}{(2\pi)^3}\int d^3\textbf{s}\,e^{-i\textbf{q}\cdot\textbf{s}}R_{nl}\biggl(\textbf{r}+\frac{\textbf{s}}{2}\biggr)R_{nl}^*\biggl(\textbf{r}-\frac{\textbf{s}}{2}\biggr)\,.
\end{equation}
We define the relative momentum as $\mathbf{q}=\mathbf{p}_1-\mathbf{p}_2$, corresponding to the relative coordinate $\mathbf{r}$, and the total momentum of the produced hadron as $\mathbf{P}=\mathbf{p}_1+\mathbf{p}_2$. Without loss of generality and employing the rotational invariance, we choose a reference frame in which  $\mathbf{q}$ is aligned along the $\hat{z}$ axis, while $\mathbf{r}$ lies in the $x$–$z$ plane. Accordingly, we set $\mathbf{q} \equiv (0,0,q_z)$ and $\mathbf{r}\equiv(x,0,z)$.
Introducing the integration variable $\mathbf{s}$, we switch to spherical coordinates
$\mathbf{s}\equiv(s,\theta_s,\phi_s)$, where $\theta_s$ and $\phi_s$ are the polar and azimuthal angles of $\mathbf{s}$, respectively. The angle between  $\mathbf{r}$ and the $\hat{z}$ axis is denoted by $\theta$. This choice simplifies the evaluation of the Wigner function. The meson wave function entering Eq.~\eqref{Phi_M^W con variabile s} is the radial eigenfunction obtained from the Schr\"odinger equation and is expressed as
\begin{equation}
r_s^{\pm}\equiv\biggl|\textbf{r}\pm\frac{\textbf{s}}{2}\biggr|=\sqrt{r^2+\frac{s^2}{4}\pm s_xx\pm s_zz} \,.
\end{equation}
Using spherical coordinates for $\mathbf{s}$, the integration measure and the phase factor become
\begin{equation}
d^3\mathbf{s}=s^2\sin\theta_s\,ds\,d\theta_s\,d\phi_s \,, \qquad
e^{-i\mathbf{q}\cdot\mathbf{s}}=e^{-iq s \cos\theta_s} \, .
\end{equation}
As a result, the Wigner function depends on $r$, $q$, the relative angle between $\mathbf{r}$ and $\mathbf{q}$ which is $\theta$ and the azimuthal one $\phi$ as follows
\begin{equation}\label{Eq: Calcolo W(r,q,theta,phi) Cornell}
    \begin{split}
        W(r,q,\theta,\phi)&=\frac{1}{(2\pi)^3}\int_0^{\infty}s^2ds\int_0^{\pi}d\theta_s\,\sin{\theta_s}\\
        &\times\int_0^{2\pi}d\phi_s\,e^{-iq_zs\cos{\theta_s}}R_{nl}\bigl(r_s^+\bigr)\\
         &\times R_{nl}^*\bigl(r_s^-\bigr)Y_{lm}(\theta,\phi)Y^*_{lm}(\theta,\phi)\,,
        \end{split}
\end{equation}
and is normalized in phase-space as
\begin{equation}\label{Wigner Normalization}
    \int d^3\textbf{r}\int \frac{d^3\textbf{q}}{(2\pi)^3}\,W(\textbf{r},\textbf{q})=1\,.
\end{equation}

\begin{figure*}[]
    \centering
    \includegraphics[width=1.\linewidth]{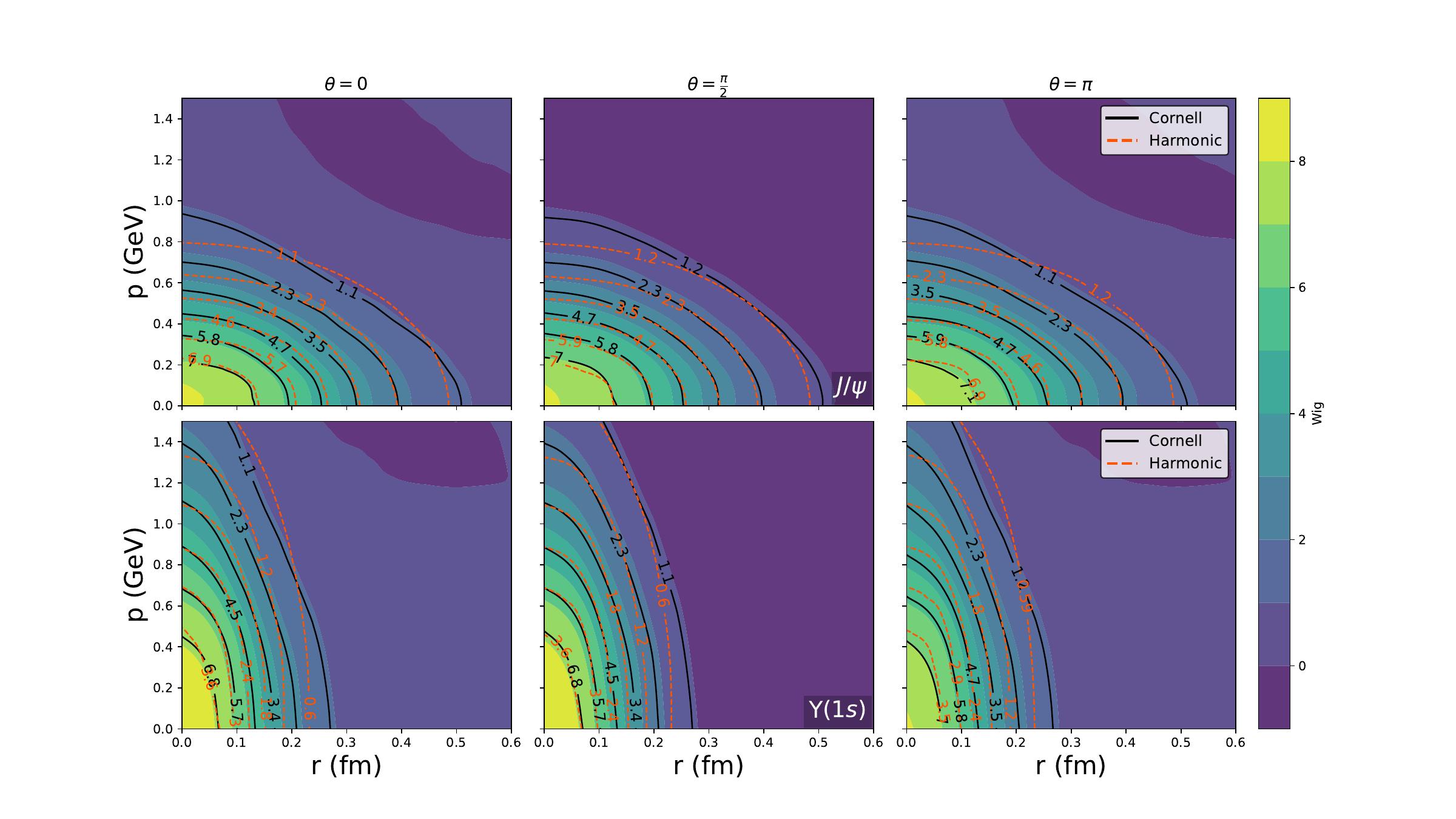}
    \caption{Two-dimensional contour plots of the quarkonium Wigner function $W(\mathbf{r},\mathbf{p})$ in relative coordinate $r$ and relative momentum $p$, shown for three different angles $\theta$ ($0,\, \pi/2,\, \pi$). The upper (lower) row corresponds to $J/\psi$ $(\Upsilon(1S)$). Colored shading indicates the magnitude of $W$, while contour lines compare two wave-function models: solid black curves are obtained from the Cornell potential, while red dashed curves from a harmonic potential. 
}
    \label{fig:Fig1}
\end{figure*}
In Figure~\ref{fig:Fig1}, we show the phase-space structure of the quarkonium Wigner function as a function of the relative variables $(r,p)$ and the angle $\theta$. For each $\theta$, the Cornell contour lines (black solid lines) are directly compared with the Wigner function derived from harmonic-oscillator potential (red dashed lines). In the charmonium case $J/\psi$, the two sets of contour lines largely overlap in the whole range of $(r,p)$ and for the three angles, indicating that the harmonic potential captures the whole phase-space of the Cornell wave function reasonably well. For bottomonium $\Upsilon(1S)$, we observe a clear deviation from the harmonic approximation. The Cornell contour lines extend to larger relative separations $r$ than the harmonic ones, i.e. the Cornell Wigner function is broader in coordinate space. This broadening signals a larger effective spatial extension of the bound-state wave function in the Cornell potential case compared to the harmonic approximation. The comparison between the two rows also highlights that the $\Upsilon(1S)$ is more tightly bound than the $J/\psi$. The $\Upsilon$ Wigner function is more localized in coordinate space (smaller $r$) and extends to higher relative momenta $p$ than the $J/\psi$, reflecting the expected hierarchy in binding energies.

\section{Coalescence plus fragmentation}
Quarkonium production in high-energy hadronic and nuclear collisions is governed by the interplay between perturbative heavy-quark pair creation and non-perturbative bound-state formation. In the presence of dense QCD matter, quarks with small relative momentum and close in coordinate space can efficiently recombine, leading to an enhanced production of bound states at low and intermediate transverse momentum. We show that a complete description of quarkonium production over the entire transverse-momentum range can be achieved by consistently accounting for both coalescence and fragmentation mechanisms, together with the feed-down coming from non-prompt contributions.

In this work, we adopt a hybrid coalescence-plus-fragmentation approach, inspired by the Catania model \cite{Minissale:2015zwa,Plumari:2017ntm}, and extend it to the study of quarkonium formation. In this scheme, heavy quarks and antiquarks that do not form open flavor hadrons or quarkonia via coalescence are converted into final states through fragmentation, ensuring probability conservation. Within the Wigner formalism, quarkonium formation via coalescence is described as an overlap in phase space between the two-particle distribution of the heavy quark-antiquark pair and the Wigner distribution of the produced quarkonium state. In this approach, the coalescence multi-dimensional integral allows to evaluate the transverse momentum spectrum of hadrons. In particular, for a quarkonium state $H$ formed by a heavy quark–antiquark pair, the transverse momentum spectrum can be written as

\begin{eqnarray}
    & &\frac{dN_H}{d^2p_T}=g_H\int\prod_{i=1}^2\frac{d^3p_i}{(2\pi)^3E_i}p_i\cdot d\sigma_i\,f_{Q_i}(x_i;p_i) \nonumber \\
    &&\times f_H(x_1,x_2;p_1,p_2)\,\delta^{(2)}\biggl(p_T-\sum_{i=1}^2p_{iT}\biggr)\,,
\end{eqnarray}
where $f_{Q_i}$, with $Q_i=q,\bar{q}$, denote the phase-space distributions of the heavy quark or antiquark, $f_H$ is the Wigner distribution of the quarkonium state constructed from the bound-state wave function discussed in the above section, and $g_H=(2J_H+1)/[(2s_Q+1)(2s_{\bar{Q}}+1)N_c^2]=1/12$ is the statistical degeneracy factor accounting for spin and color configurations, where $J_H$ is the total spin of quarkonia, $s_Q=s_{\bar{Q}}=1/2$ is the quark (antiquark) spin and $N_c=3$ is the number of color. The delta function enforces transverse-momentum conservation.

Within our hybrid approach, heavy quark-antiquark pairs that do not hadronize via coalescence are assumed to produce quarkonium states through fragmentation, with a probability
\begin{equation}
P_{\mathrm{frag}}(p_T)=1-P_{\mathrm{coal}}^{\mathrm{tot}}(p_T)\,,
\end{equation}
which determines the effective parton distribution $dN_{\mathrm{fragm}}/d^{2}p_T\,dy$. The fragmentation scale is set to $Q^2=(p_{\mathrm{had}}/2z)^2$. The final quarkonium spectra from fragmentation are then obtained by convoluting the momentum distribution of the non-coalescing heavy quarks (antiquarks) with the corresponding fragmentation function and integrating over the full kinematic range of $z$:
\begin{equation}
\frac{dN_{\mathrm{had}}}{d^{2}p_T\,dy}
=\sum_{Q}\int dz \,
\frac{dN_{\mathrm{fragm}}}{d^{2}p_T\,dy}
\,D_{\mathrm{had}/Q}(z,Q^2) \,,
\label{Eq:frag}
\end{equation}
where $D_{\mathrm{had}/Q}(z,Q^2)$ denotes the fragmentation function describing the production of a given quarkonium state from a heavy quark ($Q=c,b$), and $z=p_{\mathrm{had}}/p_{Q}$ represents the fraction of the heavy-quark momentum carried by the produced quarkonium.

In this work, the fragmentation component of quarkonium production is modeled using leading-order (LO) fragmentation functions for heavy quarks (antiquarks) into quarkonia, as developed in Ref.~\cite{Zheng:2019dfk}. These calculations provide a theoretically consistent description of the $c \rightarrow J/\psi$, $\psi(2S)$ and $b \rightarrow \Upsilon(1S)$, $\Upsilon(2S)$ fragmentation process, accountig for both the fragmentation functions and the corresponding fragmentation fractions. 
The latter are calculated by integrating the following LO heavy-quark fragmentation functions over the full range $z\in[0,1]$:
\begin{align}
    D_{Q\rightarrow H}^{LO}(z,Q^2)=&\frac{8\alpha_s^2(Q^2)z(1-z)^2|R_S^{(n)}(0)|^2}{27\pi(2-z)^6m_Q^3} \nonumber \\ 
    \times&(5z^4-32z^3+72z^2-32z+16)\,,
\end{align}
where $n=1,2$, $m_Q=m_c,m_b$, and the input parameters are set to the values reported in Table \ref{Tab:TABLE III}.

\begin{table}[h!]
\centering
\begin{tabular}{| c | c |}
\hline
Charmonium & Bottomonium \\
\hline
$\alpha_s(2m_c)=0.259$ & $\alpha_s(2m_b)=0.180$ \\
$|R_{J/\Psi}(0)|^2 = 0.81\,\text{GeV}^3$ & $|R_{\Upsilon}(0)|^2 = 6.48\,\text{GeV}^3$ \\
$|R_{\Psi(2S)}(0)|^2 = 0.53\,\text{GeV}^3$ & $|R_{\Upsilon(2S)}(0)|^2 = 3.23\,\text{GeV}^3$ \\
$f(c \!\rightarrow \! J/\psi)\!=\!1.88\times10^{-4}$   &  $f(b \!\rightarrow \! \Upsilon(1S))\!=\!2.09\times10^{-5}$   \\
$f(c \! \rightarrow \! \psi(2S))\!=\!1.23\times10^{-4}$   &  $f(b\! \rightarrow \!\Upsilon(2S))\!=\!1.11\times10^{-5}$   \\
\hline
\end{tabular}
\label{Tab:TABLE III}
\caption{Fragmentation function parameters \cite{Zheng:2019dfk} and fragmentation fractions.}
\end{table}
The resulting fragmentation fractions (see Table \ref{Tab:TABLE III}) are in good agreement with the experimental measurements reported by the ALICE Collaboration in $pp$ collisions at $\sqrt{s}=5.02\,\mbox{TeV}$ and $\sqrt{s}=13\,\mbox{TeV}$ \cite{ALICE:2021dhb,ALICE:2023sgl}. We therefore use these LO fragmentation functions as input for modeling quarkonium production via fragmentation, ensuring consistency with perturbative QCD and available LHC data.

In the present work, both direct production and feed-down contributions from higher quarkonium states have been taken into account. Since experimental measurements on inclusive quarkonium production generally include decay products from excited states, accounting for these effects is essential for a consistent theoretical description of the transverse-momentum spectra.
For charmonium, feed-down contributions to the inclusive $J/\psi$ yield arise from the radiative decays of the $\chi_{cJ}(1P)$ states ($J\!=\!0,1,2$), and from the decay of the $\psi(2S)$ state. Similarly, for bottomonium, the inclusive $\Upsilon(1S)$ yield receives contributions from the decays of the $\chi_{bJ}(1P)$ states, as well as from the $\Upsilon(2S)$ and $\Upsilon(3S)$ states. The decay channels included in the calculations are those summarized in Table \ref{Tab:TABLE IV} \cite{ParticleDataGroup:2024cfk}.
\begin{table}[!h]
    \centering
    \begin{tabular}{|c|c|c|}
    \hline
         State & Decays &  BR[$\%$] \\
         \hline
        $\chi_{c0}(1P)$  & $\gamma J/\psi(1S)$ & $1.40\pm0.05$  \\   
        $\chi_{c1}(1P)$  & $\gamma J/\psi(1S)$ & $34.3\pm1.0$  \\
        $\chi_{c2}(1P)$  & $\gamma J/\psi(1S)$ & $19.0\pm1.5$  \\
        $\psi(2S)$       & $J/\psi(1S)\,\text{anything}$& $61.4\pm0.6$  \\
        \hline
        $\chi_{b0}(1P)$  & $\gamma \Upsilon(1S)$ & $1.94\pm0.27$  \\   
        $\chi_{b1}(1P)$  & $\gamma \Upsilon(1S)$ & $35.2\pm2.0$  \\
        $\chi_{b2}(1P)$  & $\gamma \Upsilon(1S)$ & $18.0\pm1.0$  \\
        $\Upsilon(2S)$   & $\pi^+\pi^-\Upsilon(1S)$&$17.85\pm0.26$\\
        $\Upsilon(2S)$   & $\pi^0\pi^0\Upsilon(1S)$&$8.6\pm0.4$  \\
        $\Upsilon(3S)$   & $\pi^+\pi^-\Upsilon(1S)$&$4.37\pm0.08$\\
        $\Upsilon(3S)$   & $\pi^0\pi^0\Upsilon(1S)$&$2.20\pm0.13$\\
        $\Upsilon(3S)$   & $\Upsilon(2S)\,\text{anything}$&$10.6\pm0.8$\\
        \hline
    \end{tabular}
    \caption{Quarkonium decays and branching ratios included for the determination of $p_T$ spectra \cite{ParticleDataGroup:2024cfk}.}
    \label{Tab:TABLE IV}
\end{table}

We present the transverse momentum spectra of inclusive $J/\psi$, $\psi(2S)$ and $\chi_{c}(1P)$ production in the charmonium sector, together with those of $\Upsilon(1S)$ and $\Upsilon(2S)$ and $\chi_{b}(1P)$ production in the bottomonium sector, at mid-rapidity for both $\sqrt{s}=5.02\,\mbox{TeV}$ and $\sqrt{s}=13\,\mbox{TeV}$. The corresponding experimental data available from LHC experiments are also shown for comparison. Both direct production and feed-down contributions are consistently included, with the latter weighted by the appropriate branching ratios reported by the Particle Data Group (PDG) \cite{ParticleDataGroup:2024cfk}.
To enable a direct comparison with inclusive experimental measurements, the non-prompt component arising from beauty-hadron decays \cite{ALICE:2021qlw,ALICE:2021edd} is evaluated within the FONLL framework described in Ref. \cite{Cacciari:2012ny}. The inclusive predictions are then obtained by summing the prompt and non-prompt contributions.

\section{Fireball modeling and heavy-quark dynamics}\label{Sect:Fireball}

The lifetime of the fireball is fixed to $\tau \!\simeq \!2.5\,\mathrm{fm}/c$, as suggested by hydrodynamic and transport studies of small collision systems at LHC energies \cite{Bozek:2013uha,Weller:2017tsr}. After this time, the system is assumed to hadronize, and quarkonium production is then evaluated within the coalescence-plus-fragmentation framework.

We therefore use in our calculations the same fireball model employed in our previous studies of open-charm and open-bottom hadrons \cite{Minissale:2020bif,Minissale:2024gxx}.
The longitudinal momentum distribution is assumed to be boost-invariant in the rapidity interval $y\in(-0.5,+0.5)$.
The fireball that we use is characterized by a lifetime $\tau=2.5 \, \mbox{fm}/c$ and a transverse radius $R=2.7 \,\mbox{fm}$, in agreement with hydrodynamic studies.

Charm and bottom quarks are predominantly produced in the early stages of high-energy hadronic collisions through hard partonic scatterings, which can be described within perturbative QCD.
In this work, we adopt total heavy-quark pair production cross
sections obtained from FONLL calculations \cite{CacciariFONLL}, including the associated theoretical uncertainties. The values used in the analysis are \(\sigma_{c\bar{c}}=0.461\,^{+\;0.577}_{-\;0.301}\,\,\mathrm{mb}\) and \(\sigma_{b\bar{b}}=(2.668\,^{+\;1.175}_{-\;1.497})\times10^{-2}\,\mathrm{mb}\) at \(\sqrt{s}=5.02\,\mbox{TeV}\), while  \(\sigma_{c\bar{c}}=0.648\,^{+\;0.774}_{-\;0.495}\,\,\mathrm{mb}\) and \(\sigma_{b\bar{b}}=(5.728\,^{+\;2.551}_{-\;2.391})\times10^{-2}\,\mathrm{mb}\)
at \(\sqrt{s}=13\,\mbox{TeV}\) \cite{CacciariFONLL}.

The formation of charmonium and bottomonium states can depend not only on the initial heavy-quark momentum distributions, but also on their subsequent evolution in the medium and on the presence of spatial and momentum correlations between heavy quarks and antiquarks. In particular, the possibility to interact with the surrounding medium can modify their phase-space distributions and consequently influences their
probability to form bound states. In order to study the effects of the subsequent in-medium features on quarkonium formation, we consider three different scenarios
before hadronization. 

\begin{itemize}
    \item \emph{Scenario I}: charm and bottom quarks are assumed to be produced in initial hard scatterings and to hadronize without further dynamics. Their momentum distributions are taken directly from perturbative QCD calculations at fixed order plus next-to-leading logarithmic (FONLL) \cite{Cacciari:2012ny,Cacciari:2015fta}.
     The positions of heavy quarks in the transverse plane are assumed to be uniformly distributed. Hence, no effects from the angular momentum correlations are taken into account.

    \item \emph{Scenario II}: heavy quarks are initially produced according to FONLL spectra but subsequently undergo in-medium evolution before hadronization. 
    The time evolution of the heavy-quark phase-space distributions is described by a relativistic Langevin transport equation coupled to a relativistic event-by-event Boltzmann approach at fixed $\eta /s$, following our previous investigations of heavy‑ion collisions at RHIC and LHC energies \cite{Plumari:2012ep,Plumari:2012xz,  Plumari:2015cfa, Scardina:2017ipo, Plumari:2019gwq, Sun:2019gxg, Sun:2020wkg,Oliva:2020doe,Sambataro:2022sns, Sambataro:2023tlv, Sun:2023adv, Sambataro:2025pop} applied for a short-lived fireball with transverse size typical of high-multiplicity proton-proton collisions. The interaction between heavy quarks and the light particles of the medium is described with an extended Quasi-Particle Model ($QPM_p$), which incorporates temperature and momentum‑dependent parton masses as required by QCD asymptotic freedom. The $QPM_p$ yields a charm and bottom quark spatial diffusion coefficient $2\pi T D_s(p\rightarrow 0)$ closed to recent lQCD results \cite{Sambataro:2024mkr,Sambataro:2025obe}. 
    \item \emph{Scenario III}: building upon \textit{Scenario II} settings, we additionally employ a non-uniform spatial distribution for the quark and antiquark positions, and we introduce a correlation in the azimuthal angle of the pair momenta. To account for the fact that heavy-quark pairs are produced in binary nucleon-nucleon collisions, we randomly sample the nucleon coordinates in the transverse plane on an event-by-event basis. We then assign a relative distance $r_{rel}$ between the quark and the antiquark according to a Rayleigh distribution,
    \begin{equation}
        p(r) \propto r\exp{\biggl(-\frac{r^2}{2\lambda_{Q\bar{Q}}^2}}\biggr)\,,
    \end{equation}
    with $r\equiv r_{rel}$, while $\lambda_{c\bar{c}}=0.35\mbox{ fm}$ and $\lambda_{b\bar{b}}=0.2\mbox{ fm}$ similar to the parameters used in \cite{Zhao:2025cnp}. Finally, we assume a Gaussian probability distribution around these positions, with a width $\omega\!=\!0.8 \mbox{ fm}$. The azimuthal correlation in momentum space is related to the perturbative production mechanism, and we therefore adopt the same correlation as obtained by EPOS4 studies \cite{Zhao:2025cnp}.
\end{itemize}

\begin{figure}[!h]
    \centering
    \includegraphics[width=1.\linewidth]{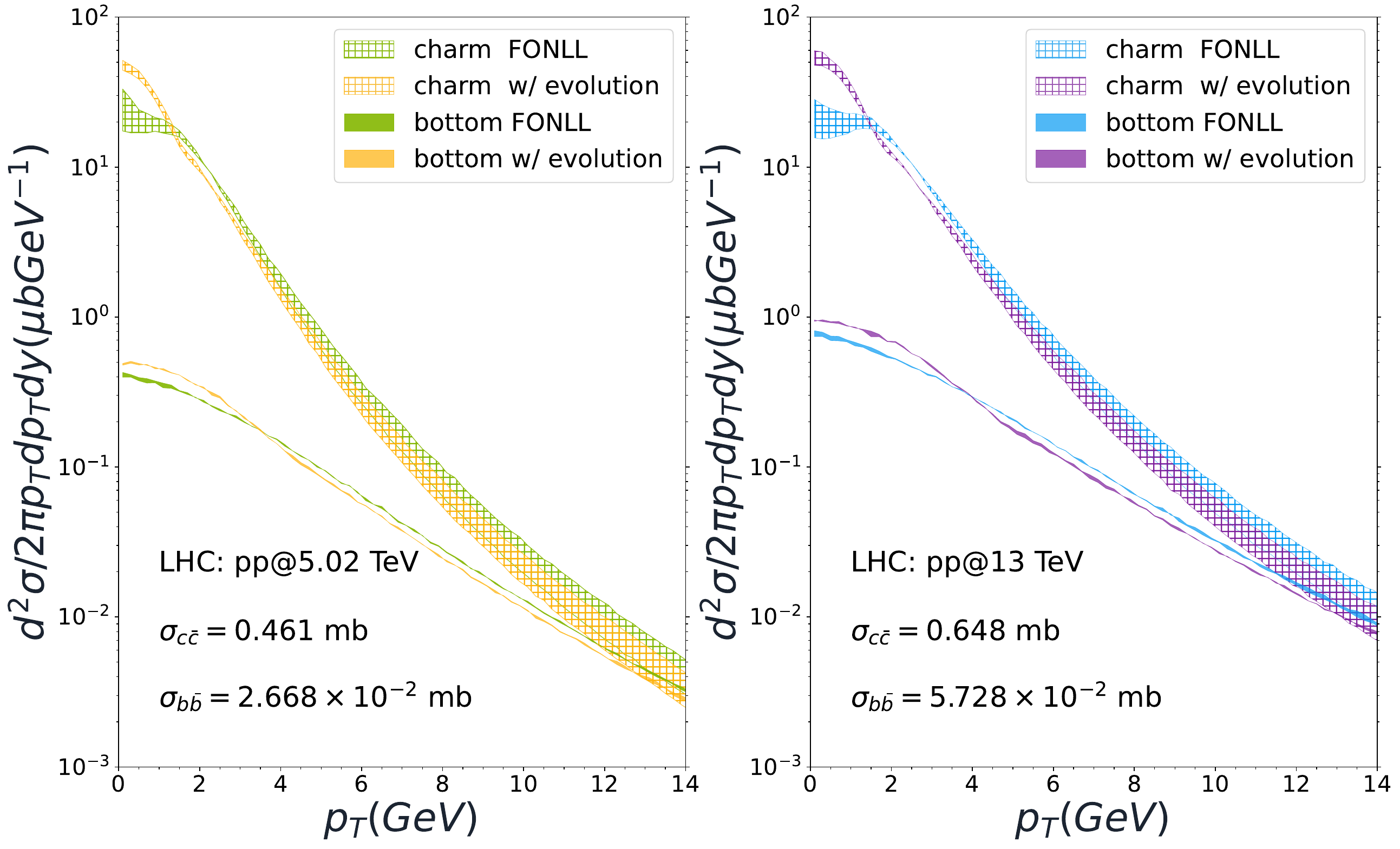}
    \caption{Initial differential cross section at mid-rapidity for charm and bottom quarks for two energies $\sqrt{s}=5.02\,\mbox{TeV}$ (left panel) and $\sqrt{s}=13\,\mbox{TeV}$ (right panel). We compare the FONLL calculations \cite{Cacciari:2012ny,Cacciari:2015fta,CacciariFONLL} with the final spectrum of charm and bottom quarks after the $pp$ medium evolution.} 
    \label{FIG:Fig2}
\end{figure}

Figure~\ref{FIG:Fig2} shows the heavy-quark transverse-momentum distributions at freeze-out in $pp$ collisions at the LHC, at $\sqrt{s}=5.02\,\mbox{TeV}$ (left panel) and $\sqrt{s}=13\,\mbox{TeV}$ (right panel), comparing the FONLL distributions \cite{CacciariFONLL} (\textit{Scenario I}) to the heavy quark distributions resulting from their in-medium evolution (\textit{Scenario II} and \textit{III}).
The evolution of heavy quarks in the medium induces a reshaping of their momentum distribution. In particular, interactions with the medium lead to a quenching of the high-$p_T$ component of the spectra, resulting in a depletion of their distribution tails at large transverse momenta. At the same time, the low-$p_T$ region becomes increasingly populated due to energy loss. Consequently, the quark momentum distributions gradually acquire a thermal-like shape, indicating the arise of partial thermalization with the medium.

\section{Results}
In this section, we present the $p_T$ spectra of $J/\psi$, $\psi(2S)$, $\chi_{c}(1P)$, $\Upsilon(1S)$, $\Upsilon(2S)$, $\Upsilon(3S)$ and $\chi_{b}(1P)$ produced in $pp$ collisions at $\sqrt{s}\!=\!5.02$ TeV and $\sqrt{s}\!=\!13$ TeV, at mid-rapidity. The results are obtained using the hybrid coalescence-plus-fragmentation approach described in the previous sections, accounting for both direct production and feed-down contributions from higher excited states. We also include the non-prompt contribution to charmonium production.

\begin{figure}[!h]
    \centering
    \includegraphics[width=0.96\linewidth]{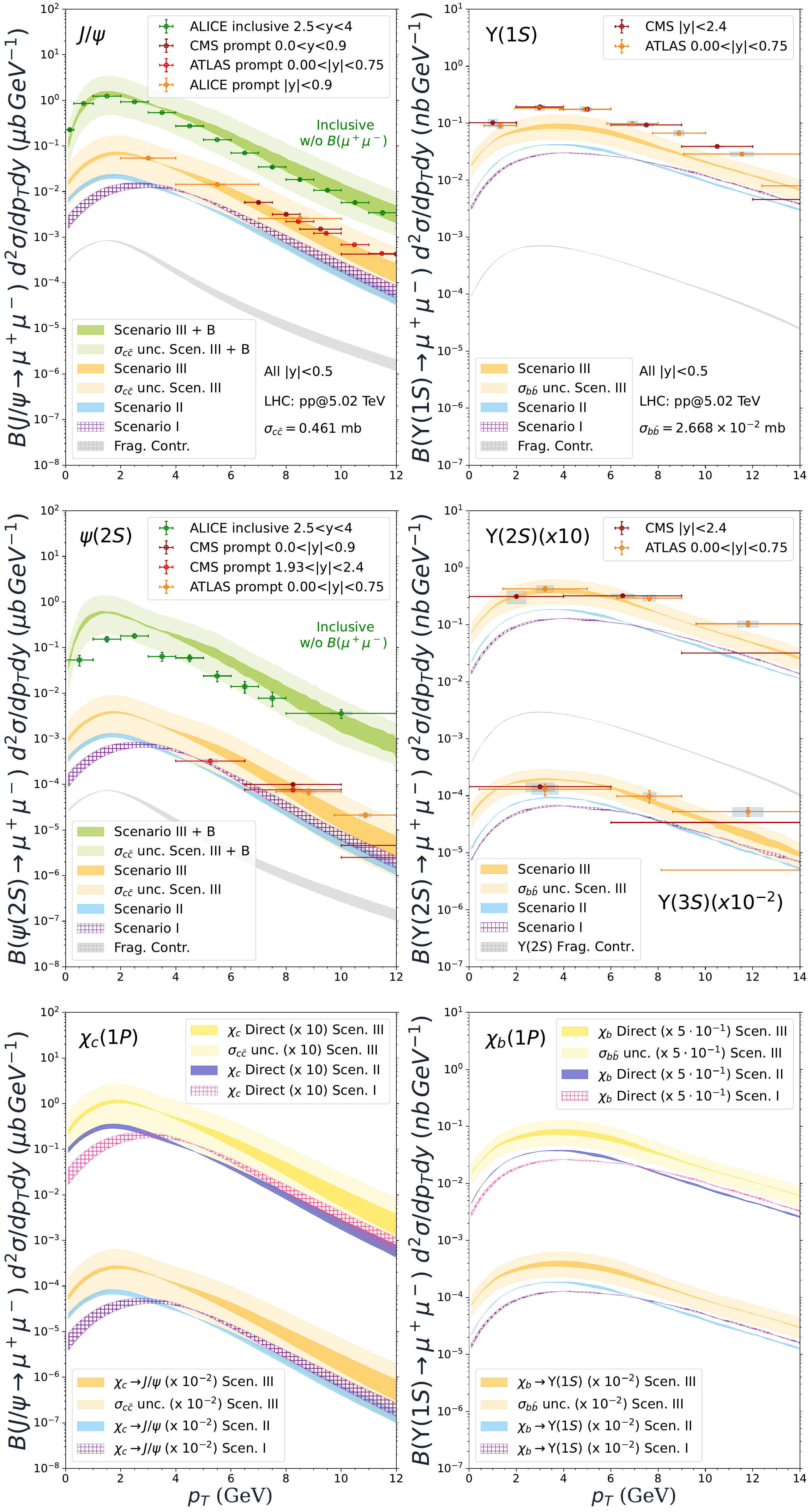}
    \caption{Double-differential cross sections, \(d^2\sigma/(dp_T\,dy)\), for charmonium (left) and bottomonium (right) production in \(pp\) collisions at \(\sqrt{s}=5.02\) TeV. The upper and middle panels show the \(J/\psi\), \(\psi(2S)\), and \(\Upsilon(nS)\) spectra (\(n=1,2,3\)), while the lower panels display direct \(\chi_c(1P)\) and \(\chi_b(1P)\) production and their radiative-decay contributions to the \(J/\psi\) and \(\Upsilon(1S)\) yields with scaling factors as indicated in the legend. Theoretical predictions are obtained in \(|y|<0.5\), with different colors denoting the three model scenarios and gray bands the fragmentation contributions. For charmonium, the green curves include \(B\)-meson decays. The \(\Upsilon(3S)\) spectrum and corresponding data are shown in the \(\Upsilon(2S)\) panel after rescaling. Dimuon branching ratios are included in the theoretical predictions and experimental data for all quarkonium states, except for the green bands. Experimental data from ALICE \cite{ALICE:2021edd,ALICE:2021qlw}, CMS \cite{CMS:2018zza,CMS:2017exb,CMS:2018gbb}, and ATLAS \cite{ATLAS:2017prf} are shown, with rapidity intervals indicated in the legend.}
    \label{FIG:Fig3}
\end{figure}

Figure~\ref{FIG:Fig3} shows the double-differential cross sections, $d^2\sigma/(dp_T\,dy)$, for the charmonium and bottomonium production in $pp$ collisions at $\sqrt{s}=5.02$ TeV. The theoretical results are in the rapidity range $|y|<0.5$ where the orange, blue, and purple bands correspond to \textit{Scenarios III}, \textit{II}, and \textit{I}, respectively, while the gray bands represent the fragmentation contribution. 
The lighter bands account for the uncertainties in the heavy-quark pair production cross sections, $\sigma_{c\bar c}$ and $\sigma_{b\bar b}$, while the darker bands are constructed using the central and upper-limit FONLL predictions. 
In the bottom panel, we show the predictions for $\chi_{c}(1P)$ and $\chi_{b}(1P)$, as well as the corresponding contributions from $\chi_{c}(1P)\rightarrow J/\psi+\gamma$ and $\chi_{b}(1P)\rightarrow\Upsilon(1S)+\gamma$.
The direct-production and radiative-decay contributions are displayed separately, with the rescaling factors indicated in the legend.
For the $J/\psi$ and $\psi(2S)$, the predictions obtained in \textit{Scenario III} are shown both including (green bands) the additional contribution from $B$-meson decays and excluding this contribution (orange bands). To allow a direct comparison with the available inclusive experimental data, the green bands are not multiplied by the corresponding dimuon branching ratios, \(B(J/\psi\rightarrow\mu^+\mu^-)\) and \(B(\psi(2S)\rightarrow\mu^+\mu^-)\).

As can be seen, both $J/\psi$ and $\psi(2S)$ are predominantly produced via coalescence when compared with the fragmentation contribution (gray bands), which accounts for the fragmentation of quarks that did not form hadrons through the coalescence mechanism. In \textit{Scenario I}, heavy quarks do not interact with the medium, and their initial momentum distributions, as obtained from FONLL, are preserved until hadronization. This scenario therefore provides a baseline for assessing the effects of subsequent in-medium evolution. 
Furthermore, the inclusion of in-medium evolution (\textit{Scenario II}) generates a pronounced enhancement at low $p_T$ (below $\sim 2$--$3$~GeV). When the formation of a small medium is assumed and the propagation of the heavy quarks through it is taken into account, the resulting distributions become softer and closer to a thermal distribution in the low-$p_T$ region. This modification enhances the overlap in phase space between the heavy quark and antiquark distributions, thereby increasing the probability of quarkonium formation through coalescence. 
Despite this enhancement, \textit{Scenario II} still underestimates the experimental data from ALICE, CMS and ATLAS Collaborations for all the species considered. The inclusion of initial-state momentum correlations and non-uniform spatial distributions, as described for \textit{Scenario III}, further enhances charmonium production. As shown in Figure \ref{FIG:Fig3}, we obtain a good description of the ALICE \cite{ALICE:2021edd,ALICE:2021qlw}, CMS \cite{CMS:2018zza,CMS:2017exb,CMS:2018gbb} and ATLAS \cite{ATLAS:2017prf} data. The $p_T$ dependence shows a similar slope as in \textit{Scenario II}, giving a good description of the behavior in the low momentum region, that is underestimated in \textit{Scenario I}.

It is also worth noting that the comparison between theoretical predictions and experimental data is affected by the different rapidity intervals considered, since the calculations are performed at midrapidity $|y|\!<\!0.5$, whereas the experimental data cover different rapidity ranges.
\begin{figure}[!h]
    \centering
    \includegraphics[width=1.\linewidth]{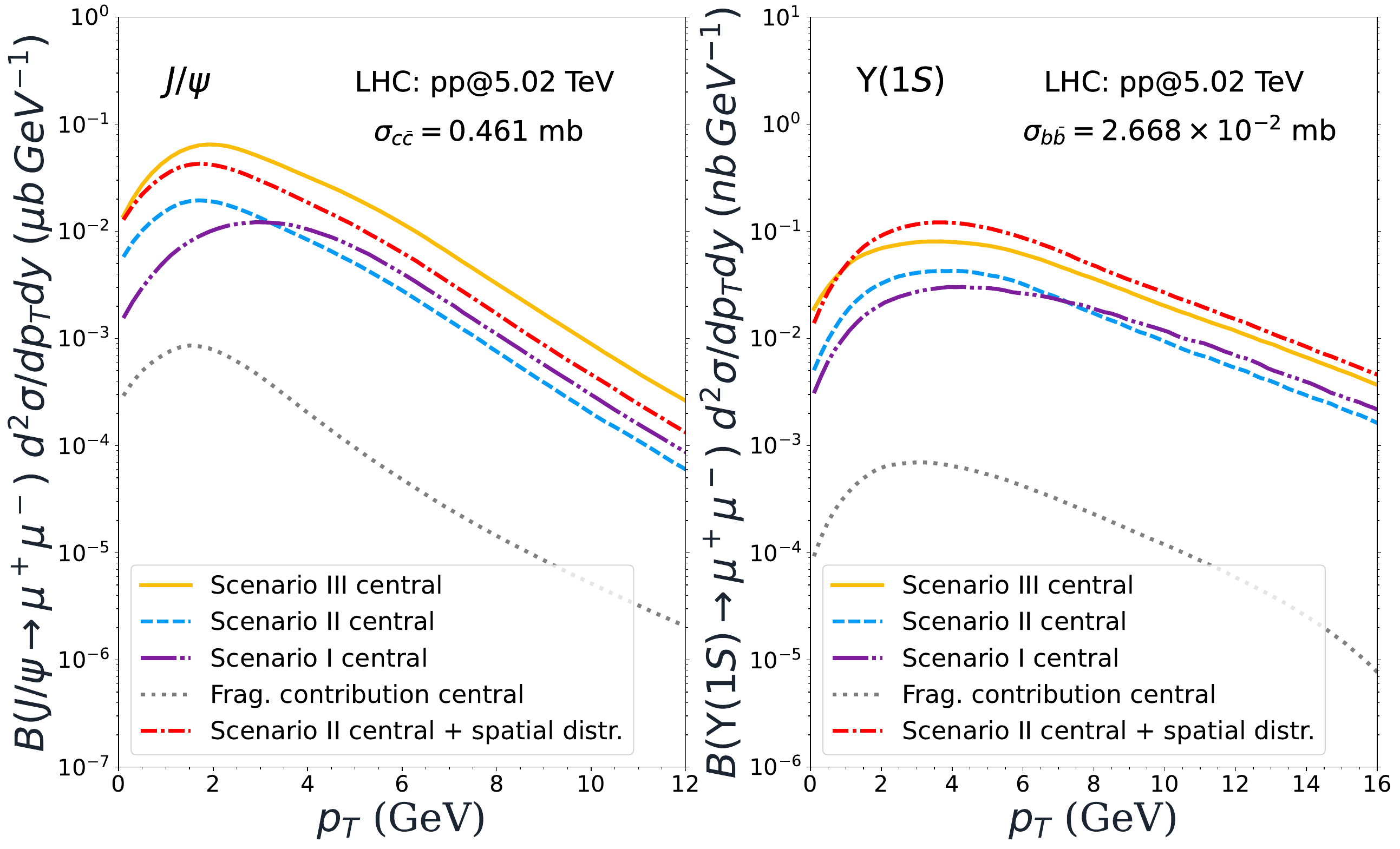}
    \caption{Differential cross sections, \(d^2\sigma/(dp_T\,dy)\), for \(J/\psi\) (left) and \(\Upsilon(1S)\) (right) production in \(pp\) collisions at \(\sqrt{s}=5.02\) TeV. The orange solid lines represent the full calculation in \textit{Scenario III}, while the blue dashed and purple dash-dotted lines correspond to \textit{Scenarios II} and \textit{I}, respectively. The red dot-dashed lines show the results obtained by including spatial correlations in \textit{Scenario II}, without momentum correlations. The gray dotted lines represent the fragmentation contributions. All curves are obtained using the central FONLL predictions.}
    \label{FIG:Fig4}
\end{figure}

In order to clarify the different contributions underlying these results, in Figure~\ref{FIG:Fig4} we compare the full calculation (orange solid lines) with an intermediate case in which only spatial correlations are added to \textit{Scenario II} (red dot-dashed curves). The comparison shows a different interplay between spatial and momentum correlations for charmonium and bottomonium. For charmonium, we observe that the spatial correlation of the $c\bar{c}$ pairs increases the coalescence probability with respect to \textit{Scenario II}. The inclusion of momentum correlations leads to a further enhancement of the $J/\psi$ production, giving for \textit{Scenario III} a production above the result obtained including only spatial correlations. The two effects therefore add constructively. For bottomonium, spatial correlations gives a similar enhancement in the production of $\Upsilon(1S)$. However, the more pronounced back-to-back momentum configuration of the $b\bar{b}$ pairs, as found in EPOS4 calculations \cite{Zhao:2025cnp}, reduces their overlap with the quarkonium Wigner function and has the effect of partially reducing the enhancement due to their spatial correlations. Consequently, the $\Upsilon(1S)$ spectrum in \textit{Scenario III} is below the prediction obtained by including only spatial correlations, while remaining above that of \textit{Scenario II}. Therefore, for both species, the enhancement relative to \textit{Scenario II} is primarily driven by the contribution of spatial correlations between heavy quarks and antiquarks, while momentum correlations modulate this effect, leading to a further enhancement for charmonium and a reduction in bottomonium production.

A similar improvement is observed for bottomonium, with \textit{Scenario III} providing a good description of the available experimental data. In particular, the predictions are compatible with CMS \cite{CMS:2018zza} and ATLAS \cite{ATLAS:2017prf} data within the uncertainty bands associated with the total \(b\bar{b}\) production cross section calculated in the FONLL framework.
For \(\Upsilon(1S)\), \(\Upsilon(2S)\) and \(\Upsilon(3S)\), the enhancement arising from in-medium evolution in \textit{Scenario II} extends to somewhat higher transverse momenta than in the charmonium case, reflecting the flatter momentum distributions of bottom quarks. The inclusion of initial-state momentum correlations and a non-uniform spatial distribution of the heavy-quark pairs in \textit{Scenario III} leads to a further improvement in the description of the bottomonium data. As shown in the right panels of Figure~\ref{FIG:Fig3}, the contribution from fragmentation to bottomonium production is almost negligible. This indicates that, within the present approach, coalescence provides the dominant production mechanism for \(\Upsilon(1S)\), \(\Upsilon(2S)\) and \(\Upsilon(3S)\) over the considered \(p_T\) range. Finally, \textit{Scenario III} provides a good description of the available experimental data for all the particles considered.

\begin{figure}[!h]
    \centering
    \includegraphics[width=0.96\linewidth]{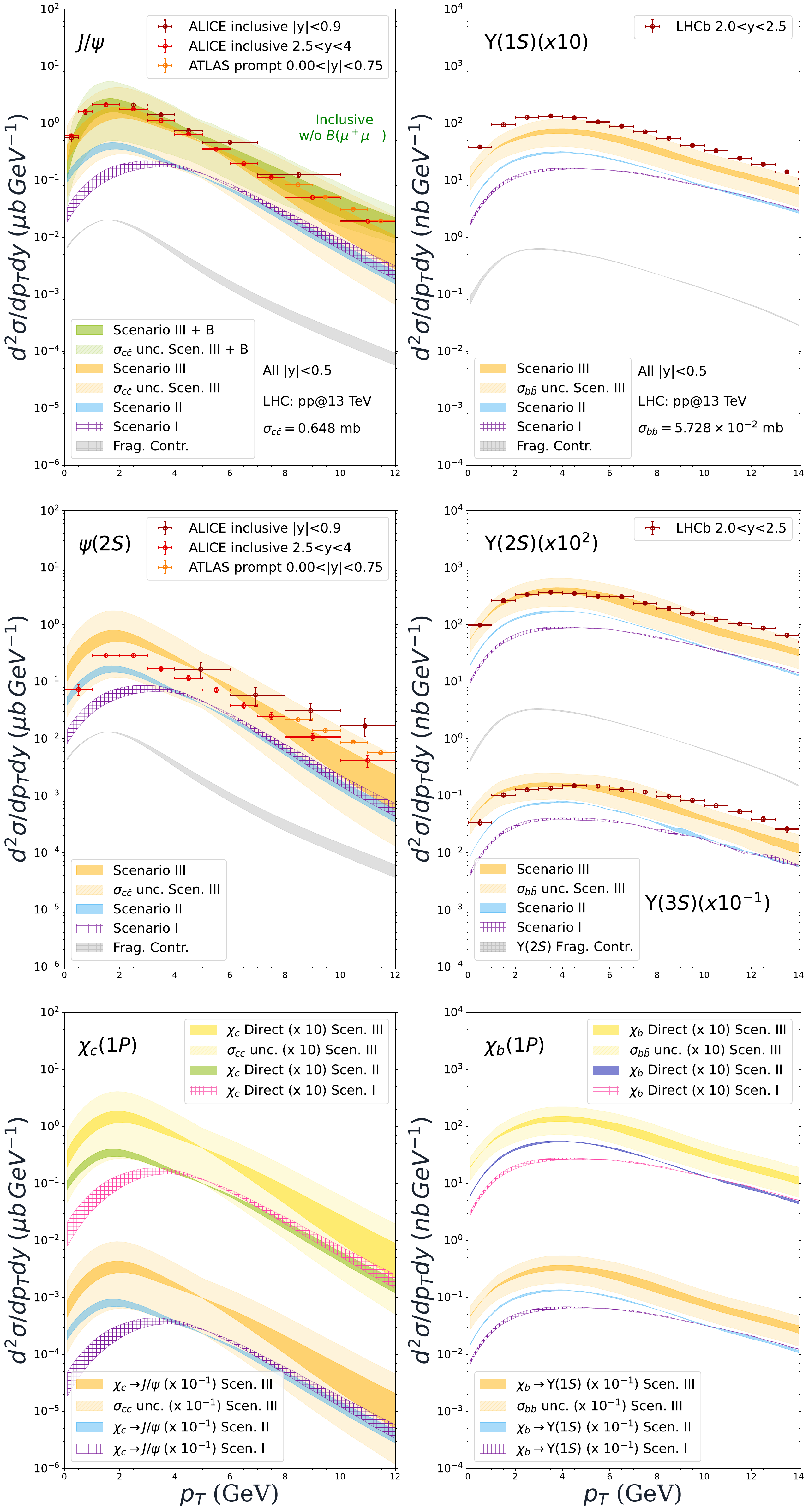}
    \caption{Double-differential cross sections, \(d^2\sigma/(dp_T\,dy)\), for charmonium (left) and bottomonium (right) production in \(pp\) collisions at \(\sqrt{s}=13\) TeV. The upper and middle panels show the \(J/\psi\), \(\psi(2S)\), and \(\Upsilon(nS)\) spectra (\(n=1,2,3\)), while the lower panels display direct \(\chi_c(1P)\) and \(\chi_b(1P)\) production and their radiative-decay contributions to the \(J/\psi\) and \(\Upsilon(1S)\) yields with scaling factors as indicated in the legend. Theoretical predictions are obtained in \(|y|<0.5\), with different colors denoting the three model scenarios and gray bands the fragmentation contributions. For charmonium, the green curves include \(B\)-meson decays. The \(\Upsilon(3S)\) spectrum and corresponding data are shown in the \(\Upsilon(2S)\) panel after rescaling. Experimental data from ALICE \cite{ALICE:2021dtt,ALICE:2026htw,ALICE:2017leg}, ATLAS \cite{ATLAS:2023qnh}, and LHCb \cite{LHCb:2018yzj} are shown, with the corresponding rapidity intervals indicated in the legend.
    }
    \label{FIG:Fig5}
\end{figure}

The enhancement observed in \textit{Scenario III} persists despite the interplay of two competing effects. On the one hand, we assume the presence of a small QGP medium in $pp$ collisions, whose interactions with heavy quarks lead to a softening of their momentum distributions, thereby enhancing quarkonium production at low $p_T$. On the other hand, the short lifetime of the system allows heavy-quark pairs to retain, until hadronization, part of the spatial and momentum correlations inherited from the initial hard scattering. For the pair distributions considered here, these spatial correlations increase the phase-space overlap relevant for coalescence, thereby enhancing quarkonium production. Therefore, the combination of these effects accounts for both the increased production and its pronounced enhancement at low $p_T$.

In Figure~\ref{FIG:Fig5} we show the double-differential cross sections, $d^2\sigma/(dp_T\,dy)$, in $pp$ collisions at $\sqrt{s}=13$ TeV, for charmonium production in the left panels and bottomonium production in the right panels.
In the lower panels, the \(\chi_c(1P)\) and \(\chi_b(1P)\) transverse-momentum spectra are reported, separating the directly produced states from those originating from radiative decays, namely \(\chi_c(1P)\rightarrow J/\psi+\gamma\) and \(\chi_b(1P)\rightarrow\Upsilon(1S)+\gamma\), respectively. The two components are rescaled by different factors, as indicated in the legend, to allow their simultaneous representation.
The results at $\sqrt{s}=13\,\mbox{TeV}$ show a similar trend to those obtained at $\sqrt{s}=5.02\,\mbox{TeV}$, suggesting that the physical interpretation developed at the lower energy remains applicable. Although the production cross sections vary with collision energy, as predicted by FONLL calculations, the interplay between heavy-quark evolution and pair correlations remains central to the coalescence contribution. Indeed, the enhancement at low $p_T$ and the complementary effects of momentum correlations in the charm and bottom sectors persist at $13\,\mbox{TeV}$. Taken together, these results highlight the importance of this interplay as a key ingredient in describing charmonium and bottomonium production across different collision energies.

\section{Conclusion}
We have studied charmonium and bottomonium production in $pp$ collisions at $\sqrt{s}=5.02\,\mbox{TeV}$ and $\sqrt{s}=13\,\mbox{TeV}$ within a coalescence-plus-fragmentation approach. For the coalescence component, we have employed quarkonium Wigner functions constructed from bound-state wave functions obtained by solving the Schr\"odinger equation for $Q\bar{Q}$ pairs using a Cornell potential. We have included excited-state feed-down and non-prompt contributions to charmonium and bottomonium production. Furthermore, we provide predictions for $P$-wave states.

In order to study the impact of heavy-quark propagation and pair correlations on charmonium and bottomonium production in small systems like $pp$ collisions at top LHC energies, we considered three scenarios: (\textit{I}) hadronization from the initial FONLL spectra without medium interactions; (\textit{II}) in-medium evolution obtained by solving a relativistic Boltzmann equation; and, finally, (\textit{III}) the additional inclusion of spatial and momentum correlations. 

We find that the in-medium evolution significantly modifies the heavy-quark spectra, driving the low-$p_T$ region toward a thermal-like distribution and, consequently, increasing the $Q\bar Q$ phase-space overlap relevant for recombination. This effect amplifies the coalescence contribution at low $p_T$, leading to an enhancement of the inclusive quarkonium yields in this momentum region and to a substantially improved agreement with LHC measurements for both charmonium and bottomonium.
However, a further enhancement is observed when the correlated pair distributions are included. At $\sqrt{s}=5.02\,\mbox{TeV}$, the complete calculation provides an improved description of the measured charmonium and bottomonium spectra. These findings highlight the central role of pair correlations in both the charm and bottom sectors. The spatial correlation increases the coalescence probability for both $c\bar{c}$ and $b\bar{b}$ pairs and is responsible for the main enhancement relative to the calculation with in-medium evolution alone. Moreover, for charmonium, we observe that momentum correlations further increase the yield, leading to good agreement with the experimental data. For bottomonium, the more pronounced back-to-back momentum configuration partially reduces the enhancement due to spatial correlations, so that the full calculation yields a lower production rate than the case with spatial correlations alone. 

In this study, we find that, within the explored momentum range, coalescence provides the dominant contribution to the calculated yields of ground and first excited states, particularly for bottomonium. The simultaneous treatment of charm and bottom quarks thus offers complementary sensitivity to heavy-quark dynamics and to the phase-space structure relevant for bound-state formation.

The results discussed in this work are consistent with a picture in which a small, short-lived deconfined medium, such as the one that could form in $pp$ collisions at top LHC energies, modifies the heavy-quark spectra while pair correlations remain relevant at hadronization. The present approach provides a unified description of $J/\psi$, $\psi(2S)$, $\Upsilon(1S)$, and $\Upsilon(2S)$ production within a common coalescence-plus-fragmentation framework, while \(\Upsilon(3S)\) production is described through coalescence alone, and also makes predictions for $\chi_c(1P)$ and $\chi_b(1P)$ mesons at $\sqrt{s}=5.02\,\mbox{TeV}$ and $\sqrt{s}=13\,\mbox{TeV}$. Although agreement with inclusive spectra does not by itself establish the formation of a QGP, the calculated medium effects are most pronounced at low $p_T$, where the differences among the three scenarios considered offer an opportunity to gain insight into heavy-quark interactions with the medium, even in such small collision systems.\\

\subsection*{Acknowledgments}
We acknowledge the funding from UniCT
under PIACERI ‘Linea di intervento 1’ (M@uRHIC)

\bibliography{ref.bib}

@article{Rothkopf:2019ipj,
    author = "Rothkopf, Alexander",
    title = "{Heavy Quarkonium in Extreme Conditions}",
    eprint = "1912.02253",
    archivePrefix = "arXiv",
    primaryClass = "hep-ph",
    doi = "10.1016/j.physrep.2020.02.006",
    journal = "Phys. Rept.",
    volume = "858",
    pages = "1--117",
    year = "2020"
}

@article{Dong:2019unq,
    author = "Dong, Xin and Greco, Vincenzo",
    title = "{Heavy quark production and properties of Quark{\textendash}Gluon Plasma}",
    doi = "10.1016/j.ppnp.2018.08.001",
    journal = "Prog. Part. Nucl. Phys.",
    volume = "104",
    pages = "97--141",
    year = "2019"
}

@article{Akamatsu:2011se,
    author = "Akamatsu, Yukinao and Rothkopf, Alexander",
    title = "{Stochastic potential and quantum decoherence of heavy quarkonium in the quark-gluon plasma}",
    eprint = "1110.1203",
    archivePrefix = "arXiv",
    primaryClass = "hep-ph",
    reportNumber = "BI-TP-2011-32, BI-TP-2011/32",
    doi = "10.1103/PhysRevD.85.105011",
    journal = "Phys. Rev. D",
    volume = "85",
    pages = "105011",
    year = "2012"
}

@article{Brambilla:2016wgg,
    author = "Brambilla, Nora and Escobedo, Miguel A. and Soto, Joan and Vairo, Antonio",
    title = "{Quarkonium suppression in heavy-ion collisions: an open quantum system approach}",
    eprint = "1612.07248",
    archivePrefix = "arXiv",
    primaryClass = "hep-ph",
    reportNumber = "ICCUB-16-044, TUM-EFT-55-14",
    doi = "10.1103/PhysRevD.96.034021",
    journal = "Phys. Rev. D",
    volume = "96",
    number = "3",
    pages = "034021",
    year = "2017"
}

@article{Katz:2015qja,
    author = "Katz, Roland and Gossiaux, Pol Bernard",
    title = {{The Schr{\"o}dinger{\textendash}Langevin equation with and without thermal fluctuations}},
    eprint = "1504.08087",
    archivePrefix = "arXiv",
    primaryClass = "quant-ph",
    doi = "10.1016/j.aop.2016.02.005",
    journal = "Annals Phys.",
    volume = "368",
    pages = "267--295",
    year = "2016"
}

@article{Delorme:2024rdo,
    author = "Delorme, St{\'e}phane and Katz, Roland and Gousset, Thierry and Gossiaux, Pol Bernard and Blaizot, Jean-Paul",
    title = "{Quarkonium dynamics in the quantum Brownian regime with non-abelian quantum master equations}",
    eprint = "2402.04488",
    archivePrefix = "arXiv",
    primaryClass = "hep-ph",
    reportNumber = "IFJPAN-IV-2024-3",
    doi = "10.1007/JHEP06(2024)060",
    journal = "JHEP",
    volume = "06",
    pages = "060",
    year = "2024"
}

@article{Brambilla:2022ynh,
    author = "Brambilla, Nora and Escobedo, Miguel {\'A}ngel and Islam, Ajaharul and Strickland, Michael and Tiwari, Anurag and Vairo, Antonio and Vander Griend, Peter",
    title = "{Heavy quarkonium dynamics at next-to-leading order in the binding energy over temperature}",
    eprint = "2205.10289",
    archivePrefix = "arXiv",
    primaryClass = "hep-ph",
    reportNumber = "TUM-EFT 169/22",
    doi = "10.1007/JHEP08(2022)303",
    journal = "JHEP",
    volume = "08",
    pages = "303",
    year = "2022",
    note = "[Erratum: JHEP 11, 079 (2025)]"
}

@article{Cacciari:2005rk,
    author = "Cacciari, Matteo and Nason, Paolo and Vogt, Ramona",
    title = "{QCD predictions for charm and bottom production at RHIC}",
    eprint = "hep-ph/0502203",
    archivePrefix = "arXiv",
    reportNumber = "LPTHE-05-03, BIOCOCCA-FT-05-4, LBNL-57063, BICOCCA-FT-05-4",
    doi = "10.1103/PhysRevLett.95.122001",
    journal = "Phys. Rev. Lett.",
    volume = "95",
    pages = "122001",
    year = "2005"
}

@article{Xu:2017hgt,
    author = "Xu, Yingru and Nahrgang, Marlene and Bernhard, Jonah E. and Cao, Shanshan and Bass, Steffen A.",
    editor = "Heinz, Ulrich and Evdokimov, Olga and Jacobs, Peter",
    title = "{A data-driven analysis of the heavy quark transport coefficient}",
    eprint = "1704.07800",
    archivePrefix = "arXiv",
    primaryClass = "nucl-th",
    doi = "10.1016/j.nuclphysa.2017.05.035",
    journal = "Nucl. Phys. A",
    volume = "967",
    pages = "668--671",
    year = "2017"
}

@article{Kniehl:2012ti,
    author = "Kniehl, B. A. and Kramer, G. and Schienbein, I. and Spiesberger, H.",
    title = "{Inclusive Charmed-Meson Production at the CERN LHC}",
    eprint = "1202.0439",
    archivePrefix = "arXiv",
    primaryClass = "hep-ph",
    reportNumber = "DESY-12-013, MZ-TH-12-07, LPSC-12019",
    doi = "10.1140/epjc/s10052-012-2082-2",
    journal = "Eur. Phys. J. C",
    volume = "72",
    pages = "2082",
    year = "2012"
}

@article{Brambilla:2022ayc,
    author = "Brambilla, Nora and Chung, Hee Sok and Vairo, Antonio and Wang, Xiang-Peng",
    title = "{Inclusive production of J/{\ensuremath{\psi}}, {\ensuremath{\psi}}(2S), and {\ensuremath{\Upsilon}} states in pNRQCD}",
    eprint = "2210.17345",
    archivePrefix = "arXiv",
    primaryClass = "hep-ph",
    reportNumber = "TUM-EFT 170/22",
    doi = "10.1007/JHEP03(2023)242",
    journal = "JHEP",
    volume = "03",
    pages = "242",
    year = "2023"
}

@article{Ma:2014mri,
    author = "Ma, Yan-Qing and Venugopalan, Raju",
    title = "{Comprehensive Description of J/{\ensuremath{\psi}} Production in Proton-Proton Collisions at Collider Energies}",
    eprint = "1408.4075",
    archivePrefix = "arXiv",
    primaryClass = "hep-ph",
    doi = "10.1103/PhysRevLett.113.192301",
    journal = "Phys. Rev. Lett.",
    volume = "113",
    number = "19",
    pages = "192301",
    year = "2014"
}

@article{Bodwin:1994jh,
    author = "Bodwin, Geoffrey T. and Braaten, Eric and Lepage, G. Peter",
    title = "{Rigorous QCD analysis of inclusive annihilation and production of heavy quarkonium}",
    eprint = "hep-ph/9407339",
    archivePrefix = "arXiv",
    reportNumber = "ANL-HEP-PR-94-24, FERMILAB-PUB-94-073-T, NUHEP-TH-94-5",
    doi = "10.1103/PhysRevD.55.5853",
    journal = "Phys. Rev. D",
    volume = "51",
    pages = "1125--1171",
    year = "1995",
    note = "[Erratum: Phys.Rev.D 55, 5853 (1997)]"
}

@article{Baier:1981uk,
    author = "Baier, R. and Ruckl, R.",
    title = "{Hadronic Production of J/psi and Upsilon: Transverse Momentum Distributions}",
    reportNumber = "BI-TP 81/06",
    doi = "10.1016/0370-2693(81)90636-5",
    journal = "Phys. Lett. B",
    volume = "102",
    pages = "364--370",
    year = "1981"
}

@article{Lansberg:2011hi,
    author = "Lansberg, J. P.",
    editor = "Schutz, Yves and Wiedemann, Urs Achim",
    title = "{$J/\psi$ production at sqrt(s)=1.96 and 7 TeV: Color-Singlet Model, NNLO* and polarisation}",
    eprint = "1107.0292",
    archivePrefix = "arXiv",
    primaryClass = "hep-ph",
    doi = "10.1088/0954-3899/38/12/124110",
    journal = "J. Phys. G",
    volume = "38",
    pages = "124110",
    year = "2011"
}

@article{Lansberg:2019adr,
    author = "Lansberg, Jean-Philippe",
    title = "{New Observables in Inclusive Production of Quarkonia}",
    eprint = "1903.09185",
    archivePrefix = "arXiv",
    primaryClass = "hep-ph",
    doi = "10.1016/j.physrep.2020.08.007",
    journal = "Phys. Rept.",
    volume = "889",
    pages = "1--106",
    year = "2020"
}

@article{Plumari:2012xz,
    author = "Plumari, Salvatore and Puglisi, Armando and Colonna, Maria and Scardina, Francesco and Greco, Vincenzo",
    editor = "Li, Bao-An and Natowitz, Joseph",
    title = "{Shear viscosity and chemical equilibration of the QGP}",
    eprint = "1209.0601",
    archivePrefix = "arXiv",
    primaryClass = "hep-ph",
    doi = "10.1088/1742-6596/420/1/012029",
    journal = "J. Phys. Conf. Ser.",
    volume = "420",
    pages = "012029",
    year = "2013"
}

@article{Sun:2023adv,
    author = "Sun, Yifeng and Plumari, Salvatore and Das, Santosh K.",
    title = "{Exploring the effects of electromagnetic fields and tilted bulk distribution on directed flow of D mesons in small systems}",
    eprint = "2304.12792",
    archivePrefix = "arXiv",
    primaryClass = "nucl-th",
    doi = "10.1016/j.physletb.2023.138043",
    journal = "Phys. Lett. B",
    volume = "843",
    pages = "138043",
    year = "2023"
}

@article{Oliva:2020doe,
    author = "Oliva, Lucia and Plumari, Salvatore and Greco, Vincenzo",
    title = "{Directed flow of D mesons at RHIC and LHC: non-perturbative dynamics, longitudinal bulk matter asymmetry and electromagnetic fields}",
    eprint = "2009.11066",
    archivePrefix = "arXiv",
    primaryClass = "hep-ph",
    doi = "10.1007/JHEP05(2021)034",
    journal = "JHEP",
    volume = "05",
    pages = "034",
    year = "2021"
}

@article{Song:2017phm,
    author = "Song, Taesoo and Aichelin, Joerg and Bratkovskaya, Elena",
    title = "{Production of primordial $J/\psi$ in relativistic $p+p$ and heavy-ion collisions}",
    eprint = "1705.00046",
    archivePrefix = "arXiv",
    primaryClass = "nucl-th",
    doi = "10.1103/PhysRevC.96.014907",
    journal = "Phys. Rev. C",
    volume = "96",
    number = "1",
    pages = "014907",
    year = "2017"
}

@article{Song:2023zma,
    author = "Song, Taesoo and Aichelin, Joerg and Zhao, Jiaxing and Gossiaux, Pol Bernard and Bratkovskaya, Elena",
    title = "{Bottomonium production in pp and heavy-ion collisions}",
    eprint = "2305.10750",
    archivePrefix = "arXiv",
    primaryClass = "nucl-th",
    doi = "10.1103/PhysRevC.108.054908",
    journal = "Phys. Rev. C",
    volume = "108",
    number = "5",
    pages = "054908",
    year = "2023"
}

@article{Chernyshev:2022gek,
    author = "Chernyshev, A. A. and Saleev, V. A.",
    title = "{Single and pair J/{\ensuremath{\psi}} production in the improved color evaporation model using the parton Reggeization approach}",
    eprint = "2211.07989",
    archivePrefix = "arXiv",
    primaryClass = "hep-ph",
    doi = "10.1103/PhysRevD.106.114006",
    journal = "Phys. Rev. D",
    volume = "106",
    number = "11",
    pages = "114006",
    year = "2022"
}

@article{Fritzsch:1977ay,
    author = "Fritzsch, Harald",
    title = "{Producing Heavy Quark Flavors in Hadronic Collisions: A Test of Quantum Chromodynamics}",
    reportNumber = "CALT-68-582",
    doi = "10.1016/0370-2693(77)90108-3",
    journal = "Phys. Lett. B",
    volume = "67",
    pages = "217--221",
    year = "1977"
}

@article{Cacciari:2015fta,
    author = "Cacciari, Matteo and Mangano, Michelangelo L. and Nason, Paolo",
    title = "{Gluon PDF constraints from the ratio of forward heavy-quark production at the LHC at $\sqrt{S}=7$ and 13 TeV}",
    eprint = "1507.06197",
    archivePrefix = "arXiv",
    primaryClass = "hep-ph",
    reportNumber = "CERN-PH-TH-2015-171",
    doi = "10.1140/epjc/s10052-015-3814-x",
    journal = "Eur. Phys. J. C",
    volume = "75",
    number = "12",
    pages = "610",
    year = "2015"
}

@article{Cacciari:2012ny,
    author = "Cacciari, Matteo and Frixione, Stefano and Houdeau, Nicolas and Mangano, Michelangelo L. and Nason, Paolo and Ridolfi, Giovanni",
    title = "{Theoretical predictions for charm and bottom production at the LHC}",
    eprint = "1205.6344",
    archivePrefix = "arXiv",
    primaryClass = "hep-ph",
    reportNumber = "CERN-PH-TH-2011-227",
    doi = "10.1007/JHEP10(2012)137",
    journal = "JHEP",
    volume = "10",
    pages = "137",
    year = "2012"
}

@article{Zheng:2019dfk,
    author = "Zheng, Xu-Chang and Chang, Chao-Hsi and Wu, Xing-Gang",
    title = "{NLO fragmentation functions of heavy quarks into heavy quarkonia}",
    eprint = "1905.09171",
    archivePrefix = "arXiv",
    primaryClass = "hep-ph",
    doi = "10.1103/PhysRevD.100.014005",
    journal = "Phys. Rev. D",
    volume = "100",
    number = "1",
    pages = "014005",
    year = "2019"
}

@article{Ortega:2018oae,
    author = "Ortega, Pablo G. and Mateu, Vicent and Entem, David R. and Fern{\'a}ndez, Francisco",
    title = "{Cornell Model Calibration with NRQCD at N$^3$LO}",
    eprint = "1811.12191",
    archivePrefix = "arXiv",
    primaryClass = "hep-ph",
    doi = "10.22323/1.336.0121",
    journal = "PoS",
    volume = "Confinement2018",
    pages = "121",
    year = "2018"
}

@article{Mateu:2018zym,
    author = "Mateu, Vicent and Ortega, Pablo G. and Entem, David R. and Fern{\'a}ndez, Francisco",
    title = {{Calibrating the Na{\"\i}ve Cornell Model with NRQCD}},
    eprint = "1811.01982",
    archivePrefix = "arXiv",
    primaryClass = "hep-ph",
    reportNumber = "IFT-UAM/CSIC-17-110, IFT-UAM/CSIC-18-109",
    doi = "10.1140/epjc/s10052-019-6808-2",
    journal = "Eur. Phys. J. C",
    volume = "79",
    number = "4",
    pages = "323",
    year = "2019"
}

@article{Ahmadov:2021lpl,
    author = "Ahmadov, A. I. and Abasova, K. H. and Orucova, M. Sh.",
    title = {{Bound State Solution Schr{\"o}dinger Equation for Extended Cornell Potential at Finite Temperature}},
    eprint = "2104.04526",
    archivePrefix = "arXiv",
    primaryClass = "hep-ph",
    doi = "10.1155/2021/1861946",
    journal = "Adv. High Energy Phys.",
    volume = "2021",
    pages = "1861946",
    year = "2021"
}

@article{ParticleDataGroup:2024cfk,
    author = "Navas, S. and others",
    collaboration = "Particle Data Group",
    title = "{Review of particle physics}",
    doi = "10.1103/PhysRevD.110.030001",
    journal = "Phys. Rev. D",
    volume = "110",
    number = "3",
    pages = "030001",
    year = "2024"
}

@article{Sambataro:2025pop,
    author = "Sambataro, Maria Lucia and Plumari, Salvatore and Das, Santosh K. and Greco, Vincenzo",
    title = "{Probing the QGP through $p_T$-differential radial flow of heavy quarks}",
    eprint = "2510.19448",
    archivePrefix = "arXiv",
    primaryClass = "hep-ph",
    month = "10",
    year = "2025"
}

@article{Sambataro:2025obe,
    author = "Sambataro, Maria Lucia and Minissale, Vincenzo and Plumari, Salvatore and Greco, Vincenzo",
    title = "{Assessing lattice QCD charm space diffusion coefficient and thermalization time by mean of D meson observables at LHC}",
    eprint = "2508.01024",
    archivePrefix = "arXiv",
    primaryClass = "hep-ph",
    doi = "10.1016/j.physletb.2025.140049",
    journal = "Phys. Lett. B",
    volume = "872",
    pages = "140049",
    year = "2026"
}

@article{Minissale:2024gxx,
    author = "Minissale, Vincenzo and Greco, Vincenzo and Plumari, Salvatore",
    title = "{Bottomed mesons and baryons production in pp collisions at s=5 TeV LHC energy within a Coalescence plus Fragmentation approach}",
    eprint = "2405.19244",
    archivePrefix = "arXiv",
    primaryClass = "hep-ph",
    doi = "10.1016/j.physletb.2024.139190",
    journal = "Phys. Lett. B",
    volume = "860",
    pages = "139190",
    year = "2025"
}

@article{Sambataro:2024mkr,
    author = "Sambataro, Maria Lucia and Greco, Vincenzo and Parisi, Gabriele and Plumari, Salvatore",
    title = "{Quasi particle model vs lattice QCD thermodynamics: extension to $N_f=2+1+1$ flavors and momentum dependent quark masses}",
    eprint = "2404.17459",
    archivePrefix = "arXiv",
    primaryClass = "hep-ph",
    doi = "10.1140/epjc/s10052-024-13276-6",
    journal = "Eur. Phys. J. C",
    volume = "84",
    number = "9",
    pages = "881",
    year = "2024"
}

@article{Zhao:2023nrz,
    author = "Zhao, Jiaxing and others",
    title = "{Hadronization of heavy quarks}",
    eprint = "2311.10621",
    archivePrefix = "arXiv",
    primaryClass = "hep-ph",
    doi = "10.1103/PhysRevC.109.054912",
    journal = "Phys. Rev. C",
    volume = "109",
    number = "5",
    pages = "054912",
    year = "2024"
}

@article{Minissale:2023dct,
    author = "Minissale, Vincenzo and Plumari, Salvatore and Sun, Yifeng and Greco, Vincenzo",
    title = "{Multi-charmed and singled charmed hadrons from coalescence: yields and ratios in different collision systems at LHC}",
    eprint = "2305.03687",
    archivePrefix = "arXiv",
    primaryClass = "hep-ph",
    doi = "10.1140/epjc/s10052-024-12571-6",
    journal = "Eur. Phys. J. C",
    volume = "84",
    number = "3",
    pages = "228",
    year = "2024"
}

@article{Sambataro:2023tlv,
    author = "Sambataro, Maria Lucia and Minissale, Vincenzo and Plumari, Salvatore and Greco, Vincenzo",
    title = "{B meson production in Pb+Pb at 5.02 ATeV at LHC: Estimating the diffusion coefficient in the infinite mass limit}",
    eprint = "2304.02953",
    archivePrefix = "arXiv",
    primaryClass = "hep-ph",
    doi = "10.1016/j.physletb.2024.138480",
    journal = "Phys. Lett. B",
    volume = "849",
    pages = "138480",
    year = "2024"
}

@article{Sambataro:2022sns,
    author = "Sambataro, Maria Lucia and Sun, Yifeng and Minissale, Vincenzo and Plumari, Salvatore and Greco, Vincenzo",
    title = "{Event-shape engineering analysis of D meson in ultrarelativistic heavy-ion collisions}",
    eprint = "2206.03160",
    archivePrefix = "arXiv",
    primaryClass = "hep-ph",
    doi = "10.1140/epjc/s10052-022-10802-2",
    journal = "Eur. Phys. J. C",
    volume = "82",
    number = "9",
    pages = "833",
    year = "2022"
}

@article{Minissale:2020bif,
    author = "Minissale, Vincenzo and Plumari, Salvatore and Greco, Vincenzo",
    title = "{Charm hadrons in pp collisions at LHC energy within a coalescence plus fragmentation approach}",
    eprint = "2012.12001",
    archivePrefix = "arXiv",
    primaryClass = "hep-ph",
    doi = "10.1016/j.physletb.2021.136622",
    journal = "Phys. Lett. B",
    volume = "821",
    pages = "136622",
    year = "2021"
}

@article{Sun:2020wkg,
    author = "Sun, Yifeng and Plumari, Salvatore and Greco, Vincenzo",
    title = "{Probing the electromagnetic fields in ultrarelativistic collisions with leptons from $Z^0$ decay and charmed mesons}",
    eprint = "2004.09880",
    archivePrefix = "arXiv",
    primaryClass = "nucl-th",
    doi = "10.1016/j.physletb.2021.136271",
    journal = "Phys. Lett. B",
    volume = "816",
    pages = "136271",
    year = "2021"
}

@article{Sun:2019gxg,
    author = "Sun, Yifeng and Plumari, Salvatore and Greco, Vincenzo",
    title = "{Study of collective anisotropies $v_2$ and $v_3$ and their fluctuations in $pA$ collisions at LHC within a relativistic transport approach}",
    eprint = "1907.11287",
    archivePrefix = "arXiv",
    primaryClass = "nucl-th",
    doi = "10.1140/epjc/s10052-019-7577-7",
    journal = "Eur. Phys. J. C",
    volume = "80",
    number = "1",
    pages = "16",
    year = "2020"
}

@article{Plumari:2019gwq,
    author = "Plumari, S.",
    title = "{Anisotropic flows and the shear viscosity of the QGP within an event-by-event massive parton transport approach}",
    doi = "10.1140/epjc/s10052-018-6510-9",
    journal = "Eur. Phys. J. C",
    volume = "79",
    number = "1",
    pages = "2",
    year = "2019"
}

@article{Plumari:2017ntm,
    author = "Plumari, Salvatore and Minissale, Vincenzo and Das, Santosh K. and Coci, G. and Greco, V.",
    title = "{Charmed Hadrons from Coalescence plus Fragmentation in relativistic nucleus-nucleus collisions at RHIC and LHC}",
    eprint = "1712.00730",
    archivePrefix = "arXiv",
    primaryClass = "hep-ph",
    doi = "10.1140/epjc/s10052-018-5828-7",
    journal = "Eur. Phys. J. C",
    volume = "78",
    number = "4",
    pages = "348",
    year = "2018"
}

@article{Scardina:2017ipo,
    author = "Scardina, Francesco and Das, Santosh K. and Minissale, Vincenzo and Plumari, Salvatore and Greco, Vincenzo",
    title = "{Estimating the charm quark diffusion coefficient and thermalization time from D meson spectra at energies available at the BNL Relativistic Heavy Ion Collider and the CERN Large Hadron Collider}",
    eprint = "1707.05452",
    archivePrefix = "arXiv",
    primaryClass = "nucl-th",
    doi = "10.1103/PhysRevC.96.044905",
    journal = "Phys. Rev. C",
    volume = "96",
    number = "4",
    pages = "044905",
    year = "2017"
}

@article{Plumari:2015cfa,
    author = "Plumari, Salvatore and Guardo, Giovanni Luca and Scardina, Francesco and Greco, Vincenzo",
    title = "{Initial state fluctuations from mid-peripheral to ultra-central collisions in a event-by-event transport approach}",
    eprint = "1507.05540",
    archivePrefix = "arXiv",
    primaryClass = "hep-ph",
    doi = "10.1103/PhysRevC.92.054902",
    journal = "Phys. Rev. C",
    volume = "92",
    number = "5",
    pages = "054902",
    year = "2015"
}

@article{Zhao:2025cnp,
    author = "Zhao, Jiaxing and Aichelin, Joerg and Gossiaux, Pol Bernard and Werner, Klaus",
    title = "{Correlations between heavy mesons and the creation of the charmonia, bottomonia, and Bc mesons in high energy pp collisions}",
    eprint = "2511.08796",
    archivePrefix = "arXiv",
    primaryClass = "hep-ph",
    doi = "10.1103/6c95-5r3p",
    journal = "Phys. Rev. D",
    volume = "113",
    number = "11",
    pages = "116022",
    year = "2026"
}

@article{Plumari:2012ep,
    author = "Plumari, S. and Puglisi, A. and Scardina, F. and Greco, V.",
    title = "{Shear Viscosity of a strongly interacting system: Green-Kubo vs. Chapman-Enskog and Relaxation Time Approximation}",
    eprint = "1208.0481",
    archivePrefix = "arXiv",
    primaryClass = "nucl-th",
    doi = "10.1103/PhysRevC.86.054902",
    journal = "Phys. Rev. C",
    volume = "86",
    pages = "054902",
    year = "2012"
}

@article{Greco:2003xt,
    author = "Greco, V. and Ko, C. M. and Levai, P.",
    title = "{Parton coalescence and anti-proton / pion anomaly at RHIC}",
    eprint = "nucl-th/0301093",
    archivePrefix = "arXiv",
    doi = "10.1103/PhysRevLett.90.202302",
    journal = "Phys. Rev. Lett.",
    volume = "90",
    pages = "202302",
    year = "2003"
}

@article{Fries:2003vb,
    author = "Fries, R. J. and Muller, Berndt and Nonaka, C. and Bass, S. A.",
    title = "{Hadronization in heavy ion collisions: Recombination and fragmentation of partons}",
    eprint = "nucl-th/0301087",
    archivePrefix = "arXiv",
    reportNumber = "DUKE-TH-03-233",
    doi = "10.1103/PhysRevLett.90.202303",
    journal = "Phys. Rev. Lett.",
    volume = "90",
    pages = "202303",
    year = "2003"
}

@article{Greco:2003mm,
    author = "Greco, V. and Ko, C. M. and Levai, P.",
    title = "{Partonic coalescence in relativistic heavy ion collisions}",
    eprint = "nucl-th/0305024",
    archivePrefix = "arXiv",
    doi = "10.1103/PhysRevC.68.034904",
    journal = "Phys. Rev. C",
    volume = "68",
    pages = "034904",
    year = "2003"
}

@article{Fries:2003kq,
    author = "Fries, R. J. and Muller, Berndt and Nonaka, C. and Bass, S. A.",
    title = "{Hadron production in heavy ion collisions: Fragmentation and recombination from a dense parton phase}",
    eprint = "nucl-th/0306027",
    archivePrefix = "arXiv",
    doi = "10.1103/PhysRevC.68.044902",
    journal = "Phys. Rev. C",
    volume = "68",
    pages = "044902",
    year = "2003"
}

@article{Molnar:2003ff,
    author = "Molnar, Denes and Voloshin, Sergei A.",
    title = "{Elliptic flow at large transverse momenta from quark coalescence}",
    eprint = "nucl-th/0302014",
    archivePrefix = "arXiv",
    doi = "10.1103/PhysRevLett.91.092301",
    journal = "Phys. Rev. Lett.",
    volume = "91",
    pages = "092301",
    year = "2003"
}

@article{Ravagli:2007xx,
    author = "Ravagli, L. and Rapp, R.",
    title = "{Quark Coalescence based on a Transport Equation}",
    eprint = "0705.0021",
    archivePrefix = "arXiv",
    primaryClass = "hep-ph",
    doi = "10.1016/j.physletb.2007.07.043",
    journal = "Phys. Lett. B",
    volume = "655",
    pages = "126--131",
    year = "2007"
}

@article{Ravagli:2008rt,
    author = "Ravagli, L. and van Hees, H. and Rapp, R.",
    title = "{Resonance Recombination Model: A Dynamical Framework for Hadronization}",
    eprint = "0806.2055",
    archivePrefix = "arXiv",
    primaryClass = "hep-ph",
    doi = "10.1103/PhysRevC.79.064902",
    journal = "Phys. Rev. C",
    volume = "79",
    pages = "064902",
    year = "2009"
}

@article{Cassing:2009vt,
    author = "Cassing, W. and Bratkovskaya, E. L.",
    title = "{Parton-Hadron-String Dynamics: an off-shell transport approach for relativistic energies}",
    eprint = "0907.5331",
    archivePrefix = "arXiv",
    primaryClass = "nucl-th",
    doi = "10.1016/j.nuclphysa.2009.09.007",
    journal = "Nucl. Phys. A",
    volume = "831",
    pages = "215--242",
    year = "2009"
}

@article{Minissale:2015zwa,
    author = "Minissale, Vincenzo and Scardina, Francesco and Greco, Vincenzo",
    title = "{Hadrons from coalescence plus fragmentation in AA collisions at energies available at the BNL Relativistic Heavy Ion Collider to the CERN Large Hadron Collider}",
    eprint = "1502.06213",
    archivePrefix = "arXiv",
    primaryClass = "nucl-th",
    doi = "10.1103/PhysRevC.92.054904",
    journal = "Phys. Rev. C",
    volume = "92",
    number = "5",
    pages = "054904",
    year = "2015"
}

@article{Oh:2009zj,
    author = "Oh, Yongseok and Ko, Che Ming and Lee, Su Houng and Yasui, Shigehiro",
    title = "{Heavy baryon/meson ratios in relativistic heavy ion collisions}",
    eprint = "0901.1382",
    archivePrefix = "arXiv",
    primaryClass = "nucl-th",
    doi = "10.1103/PhysRevC.79.044905",
    journal = "Phys. Rev. C",
    volume = "79",
    pages = "044905",
    year = "2009"
}

@article{Cho:2019lxb,
    author = "Cho, Sungtae and Sun, Kai-Jia and Ko, Che Ming and Lee, Su Houng and Oh, Yongseok",
    title = "{Charmed hadron production in an improved quark coalescence model}",
    eprint = "1905.09774",
    archivePrefix = "arXiv",
    primaryClass = "nucl-th",
    doi = "10.1103/PhysRevC.101.024909",
    journal = "Phys. Rev. C",
    volume = "101",
    number = "2",
    pages = "024909",
    year = "2020"
}

@article{He:2019vgs,
    author = "He, Min and Rapp, Ralf",
    title = "{Hadronization and Charm-Hadron Ratios in Heavy-Ion Collisions}",
    eprint = "1905.09216",
    archivePrefix = "arXiv",
    primaryClass = "nucl-th",
    doi = "10.1103/PhysRevLett.124.042301",
    journal = "Phys. Rev. Lett.",
    volume = "124",
    number = "4",
    pages = "042301",
    year = "2020"
}

@article{Bozek:2013uha,
    author = "Bozek, Piotr and Broniowski, Wojciech",
    title = "{Collective dynamics in high-energy proton-nucleus collisions}",
    eprint = "1304.3044",
    archivePrefix = "arXiv",
    primaryClass = "nucl-th",
    doi = "10.1103/PhysRevC.88.014903",
    journal = "Phys. Rev. C",
    volume = "88",
    number = "1",
    pages = "014903",
    year = "2013"
}

@article{Weller:2017tsr,
    author = "Weller, Ryan D. and Romatschke, Paul",
    title = "{One fluid to rule them all: viscous hydrodynamic description of event-by-event central p+p, p+Pb and Pb+Pb collisions at $\sqrt{s}=5.02$ TeV}",
    eprint = "1701.07145",
    archivePrefix = "arXiv",
    primaryClass = "nucl-th",
    doi = "10.1016/j.physletb.2017.09.077",
    journal = "Phys. Lett. B",
    volume = "774",
    pages = "351--356",
    year = "2017"
}

@article{ALICE:2021dtt,
    author = "Acharya, Shreyasi and others",
    collaboration = "ALICE",
    title = "{Inclusive $\text {J}/\psi $ production at midrapidity in pp collisions at $\sqrt{s} = 13$ TeV}",
    eprint = "2108.01906",
    archivePrefix = "arXiv",
    primaryClass = "nucl-ex",
    reportNumber = "CERN-EP-2021-160",
    doi = "10.1140/epjc/s10052-021-09873-4",
    journal = "Eur. Phys. J. C",
    volume = "81",
    number = "12",
    pages = "1121",
    year = "2021"
}

@article{ALICE:2021qlw,
    author = "Acharya, Shreyasi and others",
    collaboration = "ALICE",
    title = "{Inclusive quarkonium production in pp collisions at $\sqrt{s}$ = 5.02~TeV}",
    eprint = "2109.15240",
    archivePrefix = "arXiv",
    primaryClass = "nucl-ex",
    reportNumber = "CERN-EP-2021-197",
    doi = "10.1140/epjc/s10052-022-10896-8",
    journal = "Eur. Phys. J. C",
    volume = "83",
    number = "1",
    pages = "61",
    year = "2023"
}

@article{CMS:2018zza,
    author = "Sirunyan, Albert M and others",
    collaboration = "CMS",
    title = "{Measurement of nuclear modification factors of $\Upsilon$(1S), $\Upsilon$(2S), and $\Upsilon$(3S) mesons in PbPb collisions at $\sqrt{s_{_\mathrm{NN}}} =$ 5.02 TeV}",
    eprint = "1805.09215",
    archivePrefix = "arXiv",
    primaryClass = "hep-ex",
    reportNumber = "CMS-HIN-16-023, CERN-EP-2018-110",
    doi = "10.1016/j.physletb.2019.01.006",
    journal = "Phys. Lett. B",
    volume = "790",
    pages = "270--293",
    year = "2019"
}

@article{ALICE:2021edd,
    author = "Acharya, Shreyasi and others",
    collaboration = "ALICE",
    title = "{Prompt and non-prompt J/{\ensuremath{\psi}} production cross sections at midrapidity in proton-proton collisions at $ \sqrt{\mathrm{s}} $ = 5.02 and 13 TeV}",
    eprint = "2108.02523",
    archivePrefix = "arXiv",
    primaryClass = "nucl-ex",
    reportNumber = "CERN-EP-2021-152",
    doi = "10.1007/JHEP03(2022)190",
    journal = "JHEP",
    volume = "03",
    pages = "190",
    year = "2022"
}

@article{ALICE:2023sgl,
    author = "Acharya, Shreyasi and others",
    collaboration = "ALICE",
    title = "{Charm production and fragmentation fractions at midrapidity in pp collisions at $ \sqrt{\textrm{s}} $ = 13 TeV}",
    eprint = "2308.04877",
    archivePrefix = "arXiv",
    primaryClass = "hep-ex",
    reportNumber = "CERN-EP-2023-162",
    doi = "10.1007/JHEP12(2023)086",
    journal = "JHEP",
    volume = "12",
    pages = "086",
    year = "2023"
}

@article{Coci:2026puh,
    author = "Coci, Gabriele and Plumari, Salvatore and Falci, Giuseppe",
    title = "{Quantum decoherence: a study applied to quarkonium-like bound states in strongly interacting matter}",
    eprint = "2607.06137",
    archivePrefix = "arXiv",
    primaryClass = "hep-ph",
    month = "7",
    year = "2026"
}

@article{ALICE:2026htw,
    author = "Ali Hassan Abdallah, Dana and others",
    collaboration = "ALICE",
    title = "{Inclusive $ψ(2S)$ production at midrapidity in pp collisions at $\sqrt{s} = 13$ TeV}",
    eprint = "2602.22848",
    archivePrefix = "arXiv",
    primaryClass = "hep-ex",
    reportNumber = "CERN-EP-2026-042",
    month = "2",
    year = "2026"
}

@misc{CacciariFONLL,
  author       = {Cacciari, M. and Frixione, S. and Nason, P.},
  title        = {{FONLL} Calculation Tool},
  howpublished = {\url{https://www.lpthe.jussieu.fr/~cacciari/fonll/fonllform.html}},
  note         = {Accessed: October 28, 2026}
}

@article{CMS:2017exb,
    author = "Sirunyan, Albert M and others",
    collaboration = "CMS",
    title = "{Measurement of prompt and nonprompt $\mathrm{J}/{\psi }$ production in $\mathrm {p}\mathrm {p}$ and $\mathrm {p}\mathrm {Pb}$ collisions at $\sqrt{s_{\mathrm {NN}}} =5.02\,\text {TeV} $}",
    eprint = "1702.01462",
    archivePrefix = "arXiv",
    primaryClass = "nucl-ex",
    reportNumber = "CMS-HIN-14-009, CERN-EP-2017-009",
    doi = "10.1140/epjc/s10052-017-4828-3",
    journal = "Eur. Phys. J. C",
    volume = "77",
    number = "4",
    pages = "269",
    year = "2017"
}

@article{ATLAS:2017prf,
    author = "Aaboud, Morad and others",
    collaboration = "ATLAS",
    title = "{Measurement of quarkonium production in proton{\textendash}lead and proton{\textendash}proton collisions at $5.02~\mathrm {TeV}$ with the ATLAS detector}",
    eprint = "1709.03089",
    archivePrefix = "arXiv",
    primaryClass = "nucl-ex",
    reportNumber = "CERN-EP-2017-197, CERN-PH-EP-2017-197",
    doi = "10.1140/epjc/s10052-018-5624-4",
    journal = "Eur. Phys. J. C",
    volume = "78",
    number = "3",
    pages = "171",
    year = "2018"
}

@article{CMS:2018gbb,
    author = "Sirunyan, Albert M and others",
    collaboration = "CMS",
    title = "{Measurement of prompt $\psi$(2S) production cross sections in proton-lead and proton-proton collisions at $\sqrt{s_{_\mathrm{NN}}}=$ 5.02 TeV}",
    eprint = "1805.02248",
    archivePrefix = "arXiv",
    primaryClass = "hep-ex",
    reportNumber = "CMS-HIN-16-015, CERN-EP-2018-056",
    doi = "10.1016/j.physletb.2019.01.058",
    journal = "Phys. Lett. B",
    volume = "790",
    pages = "509--532",
    year = "2019"
}

@article{ALICE:2017leg,
    author = "Acharya, Shreyasi and others",
    collaboration = "ALICE",
    title = "{Energy dependence of forward-rapidity $\mathrm {J}/\psi $ and $\psi \mathrm {(2S)}$ production in pp collisions at the LHC}",
    eprint = "1702.00557",
    archivePrefix = "arXiv",
    primaryClass = "hep-ex",
    reportNumber = "CERN-EP-2017-015",
    doi = "10.1140/epjc/s10052-017-4940-4",
    journal = "Eur. Phys. J. C",
    volume = "77",
    number = "6",
    pages = "392",
    year = "2017"
}

@article{ATLAS:2023qnh,
    author = "Aad, Georges and others",
    collaboration = "ATLAS",
    title = "{Measurement of the production cross-section of $J/\psi $ and $\psi (2{\textrm{S}})$ mesons in pp collisions at $\sqrt{s} = 13$~TeV with the ATLAS detector}",
    eprint = "2309.17177",
    archivePrefix = "arXiv",
    primaryClass = "hep-ex",
    reportNumber = "CERN-EP-2023-193",
    doi = "10.1140/epjc/s10052-024-12439-9",
    journal = "Eur. Phys. J. C",
    volume = "84",
    number = "2",
    pages = "169",
    year = "2024"
}

@article{LHCb:2018yzj,
    author = "Aaij, R. and others",
    collaboration = "LHCb",
    title = "{Measurement of $\Upsilon$ production in $pp$ collisions at $\sqrt{s}$= 13 TeV}",
    eprint = "1804.09214",
    archivePrefix = "arXiv",
    primaryClass = "hep-ex",
    reportNumber = "LHCB-PAPER-2018-002, CERN-EP-2018-054",
    doi = "10.1007/JHEP07(2018)134",
    journal = "JHEP",
    volume = "07",
    pages = "134",
    year = "2018",
    note = "[Erratum: JHEP 05, 076 (2019)]"
}

@article{ALICE:2021dhb,
    author = "Acharya, Shreyasi and others",
    collaboration = "ALICE",
    title = "{Charm-quark fragmentation fractions and production cross section at midrapidity in pp collisions at the LHC}",
    eprint = "2105.06335",
    archivePrefix = "arXiv",
    primaryClass = "nucl-ex",
    reportNumber = "CERN-EP-2021-088",
    doi = "10.1103/PhysRevD.105.L011103",
    journal = "Phys. Rev. D",
    volume = "105",
    number = "1",
    pages = "L011103",
    year = "2022"
}

@article{Cacciari:1998it,
    author = "Cacciari, Matteo and Greco, Mario and Nason, Paolo",
    title = "{The $p_T$ spectrum in heavy-flavour hadroproduction.}",
    eprint = "hep-ph/9803400",
    archivePrefix = "arXiv",
    reportNumber = "CERN-TH-98-77, LPTHE-ORSAY-98-11, IFUM-613-FT, LNF-98-008-P",
    doi = "10.1088/1126-6708/1998/05/007",
    journal = "JHEP",
    volume = "05",
    pages = "007",
    year = "1998"
}

@article{Zhao:2023dvk,
    author = "Zhao, Jiaxing and Gossiaux, Pol Bernard and Song, Taesoo and Bratkovskaya, Elena and Aichelin, Joerg",
    title = "{Quarkonium production in high energy pp collisions}",
    eprint = "2312.11349",
    archivePrefix = "arXiv",
    primaryClass = "hep-ph",
    doi = "10.1051/epjconf/202429609014",
    journal = "EPJ Web Conf.",
    volume = "296",
    pages = "09014",
    year = "2024"
}

\end{document}